\documentclass[9pt,twocolumn]{extarticle}
\usepackage[a4paper,margin=18mm]{geometry}
\usepackage{times,mathptmx}
\usepackage[numbers,sort&compress]{natbib}
\usepackage{graphicx,textcomp}
\usepackage{balance,fancyhdr,helvet,fix-cm}
\usepackage{amsmath,amssymb,bm,booktabs}
\usepackage[format=plain,justification=justified,singlelinecheck=false,font=small,labelfont=bf,labelsep=space]{caption}
\usepackage[hidelinks]{hyperref}
\hypersetup{pdftitle={What single-cell mechanics can constriction rheometry read? Identifiability theory and pore-geometry design},pdfauthor={Mengren Wu, Zhifeng Zhang, Julian Olszewski, Zijian Liu, Zhangli Peng, Renjie Ning, Yuan Gao, Jie Xu},pdfsubject={Constriction transit rheometry},pdfcreator={LaTeX},pdfproducer={pdfTeX}}
\newcommand{\suppLeading}{13.05}
\begin{document}
\urlstyle{same}
\raggedbottom
\twocolumn[
\begin{@twocolumnfalse}
\begin{center}
{\LARGE\bfseries What single-cell mechanics can constriction rheometry read?\\Identifiability theory and pore-geometry design\par}
\vspace{10pt}
{\normalsize Mengren Wu$^a$, Zhifeng Zhang$^b$, Julian Olszewski$^c$, Zijian Liu$^c$, Zhangli Peng$^d$, Renjie Ning$^e$, Yuan Gao$^e$ and Jie Xu$^{c,*}$\par}
\vspace{7pt}
{\footnotesize $^{a}$ Department of Mechanical Engineering, Stanford University, Stanford, California 94305, USA\\[2pt]
$^{b}$ D1 Computing Inc, Newark, DE 19711, USA\\[2pt]
$^{c}$ Department of Mechanical and Industrial Engineering, University of Illinois Chicago, Chicago, Illinois 60607, USA\\[2pt]
$^{d}$ Department of Biomedical Engineering, University of Illinois Chicago, Chicago, Illinois 60607, USA\\[2pt]
$^{e}$ Department of Mechanical Engineering, University of Memphis, Memphis, Tennessee 38152, USA\par}
\vspace{4pt}
{\footnotesize $^*$Corresponding author: \href{mailto:jiexu@uic.edu}{jiexu@uic.edu}\par}
\end{center}
\vspace{8pt}
\noindent Can two cells of the same size cross a pore in the same time yet differ in viscosity? For a cell modelled as a Newtonian drop, a thicker lubricating film can offset a higher viscosity. At high pressure, the product of pressure drop and transit time gives the resistance integrated over the passage. We ask which parts of that resistance a change in pore geometry can resolve. We generated four transit times at two pore radii with film thickness proportional to radius. Fitting a common thickness reproduced all four times to within 1\% yet underestimated viscosity by 45\%. The same fit predicted a transit time 28\% too long when the pore length doubled. For a long drop with a thin mobile film, comparing two lengths at one radius over the same pressures separates wall and opening losses to leading order if the film thickness and opening coefficient stay fixed. In simulations of freely deforming drops, the inferred viscosity absorbed much of the error in the assumed opening coefficient. At the assumed timing precision, the times chiefly determine the product of viscosity and this coefficient. An absolute viscosity thus requires an independent calibration of the opening loss.
\vspace{14pt}
\end{@twocolumnfalse}
]
\section{Introduction}

\begin{figure*}[t]
\centering
\includegraphics[width=0.99\textwidth]{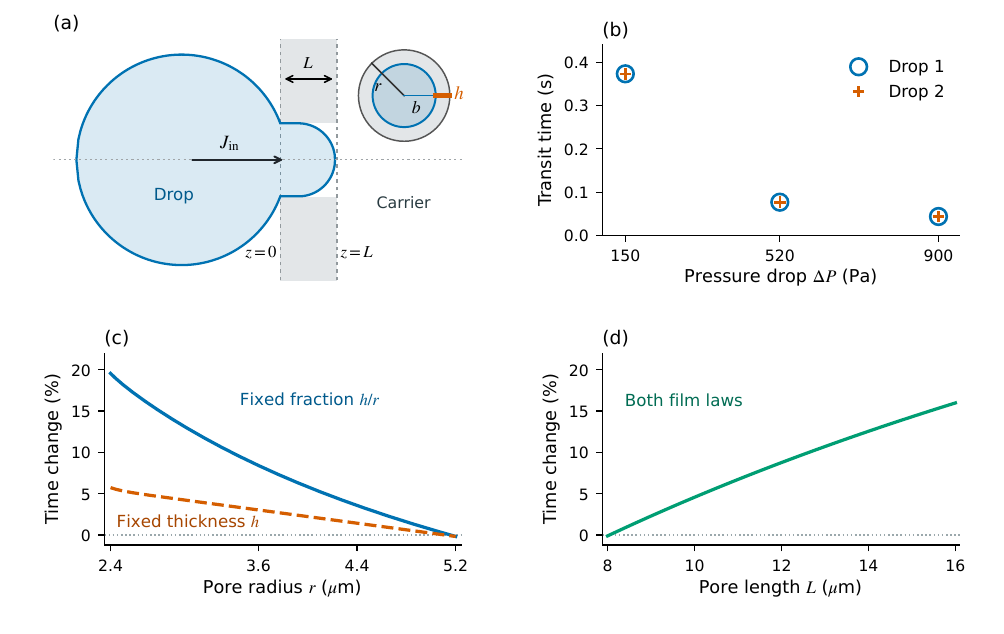}
\caption{Two drops of radius 15~{\fontfamily{ptm}\selectfont\textmu}m with different viscosities. (a) Drop 1 entering a pore of radius $r$ and length $L$. The inset enlarges the film of thickness $h$ around the core of radius $b$. (b) Times at three pressures, equal within 0.10\%, for a pore of radius 5.2~{\fontfamily{ptm}\selectfont\textmu}m and length 8~{\fontfamily{ptm}\selectfont\textmu}m. (c,d) Time change relative to drop 1, $100(T_2/T_1-1)$, at each geometry. Each drop retains either its own fraction or its own thickness from (b). (c) Radius varies at fixed length and 400~Pa. (d) Length varies at fixed radius and 520~Pa.}
\label{fig:pair}
\end{figure*}

Consider two cells of equal size that take the same time to cross a pore. One may have a more viscous interior and slide more easily along the wall. A thin layer of liquid between the cell and the wall can compensate for the added internal resistance. Would the same pair still take equal times in a longer or narrower pore (Fig.~\ref{fig:pair})? The answer depends on which part of the resistance changes with the geometry.

Single-cell assays probe mechanical differences by stretching, indentation or deformation in flow~\cite{guck2005,rosenbluth2006,otto2015}. In constrictions, grouping cells by diameter reduces the variability in transit time~\cite{nyberg2016}. Several assays combine timing with diameter, extension or velocity measurements~\cite{raj2017,haider2024}. Nyberg \emph{et al.} followed cell shape during entry and used gel beads to calibrate stress, allowing them to infer an apparent modulus and a power-law exponent~\cite{nyberg2017}. Electrical signals can also report size and deformation~\cite{kim2018,feng2022,jarmoshti2025}.

The geometry of a constriction affects how a particle deforms during passage~\cite{zhangreview2018}. Successive constrictions can also serve distinct purposes. Preira \emph{et al.} used them to control leakage and estimate apparent viscosity~\cite{preira2013}. Sano \emph{et al.} combined two constriction sizes with electrical detection to assess size and deformability in a single run~\cite{sano2019}. These experiments raise a question about the role of the second pore. Does it supply size information that we could obtain independently, or does it probe another aspect of the flow?

Which properties a transit time reflects depends on the mechanical model. Secomb and Hsu predicted that red-cell transit times were sensitive to volume and membrane viscosity but often changed little with internal viscosity~\cite{secomb1996}. Hochmuth and Needham fitted a Newtonian model to neutrophil aspiration data and used the entry time to estimate passage times through short pores~\cite{hochmuth1990}. We retain their emphasis on entry while including the time up to complete exit. We use a Newtonian drop with constant interfacial tension as a model of a cell. The inferred viscosity is an effective parameter of this model.

Curvature sets a pressure scale for entry, and flow inside and outside the drop sets the rate of passage~\cite{jensen2004,chio2006,zhang2014,zhang2015,zhang2018pof}. Our previous theory with Tang and colleagues combined capillarity, internal flow, lubrication and opening losses for a cylindrical pore~\cite{tang2023}. Borbas \emph{et al.} treated passage through a slit~\cite{borbas2023}. Khan \emph{et al.} measured passage times and friction in microchannels and used a force balance to estimate film thickness~\cite{khan2017}. They found that both friction and the estimated thickness depended on drop viscosity. This coupling complicates the inverse problem. To infer viscosity from times alone, one must distinguish a change in internal dissipation from a change in lubrication.

Varying geometry can separate sources of dissipation. At fixed shear rate, Bagley plotted pressure drop against the ratio of capillary length to radius. Extrapolation to zero pressure gave the end correction~\cite{bagley1957}. Evans and Yeung aspirated each granulocyte into two pipettes of different diameters at two excess pressures each~\cite{evansyeung1989}. Cortical dissipation in their model mattered more in the smaller pipette. Comparing the measured resistances across diameters, they inferred a small contribution from the cortex relative to the cell interior. They used a calculated entry resistance to infer apparent viscosity. Tsai \emph{et al.} describe a related conversion from entry rate to viscosity for neutrophils~\cite{tsai1993}.

In a through-pore measurement the drop crosses a second opening. A liquid film sets the core radius while the length exposed to wall shear changes as the drop enters and leaves. Can we separate these contributions well enough to infer viscosity?

Can different viscosities give exactly the same ideal observations in a specified model? This is a question of structural identifiability~\cite{raue2009}. In practice we have a finite number of passages, and we know the times, cell sizes and pressures only to within experimental error. The precision with which we can then estimate viscosity determines its practical identifiability.

We ask how pore geometry affects viscosity estimates for a long drop with a thin mobile film. A change in pore length alters the distance over which the wall resists motion while preserving the two openings. We use this distinction to test a film assumption that fits transit times at two radii closely. We then ask how precisely the times can distinguish viscosity from the coefficient that sets the opening loss.

\section{Theory and methods}
To calculate the time spent at each stage of passage, we track how much of the drop has crossed each opening. The applied pressure must overcome a capillary load. The remaining pressure drives flow against viscous resistance.

\subsection{A volume coordinate for passage}

A pressure drop $\Delta P$ drives a Newtonian drop through a circular pore of radius $r$ and length $L$. The effective tension $\sigma$ is uniform. We use $\eta_d$ and $\eta_0$ for the drop and carrier viscosities, as in our earlier theory~\cite{tang2023}. We neglect inertia and gravity. Timing begins with a flat leading interface at the inlet and ends with a flat trailing interface at the outlet. This definition excludes approach and shape recovery. An experimental comparison would require images of both interfaces at the pore mouths or a detector calibrated against these events.

We describe the film by its thickness $h$ or by the fraction $f$ of the pore radius that it occupies. The drop volume defines its equivalent spherical radius $R_d$. The film thickness, core radius and core area are
\begin{equation}
 h=fr,\qquad b=r-h,\qquad A_c=\pi b^2 .
 \label{eq:lengths}
\end{equation}
We express volumes as lengths by dividing by the core area. A hemisphere of radius $b$ then has length $H$ and the entire drop has length $D$, where
\[
 H=\frac{2b}{3},\qquad D=\frac{V_d}{A_c},\qquad
 V_d=\frac{4\pi R_d^3}{3}.
\]
We require $L\ge b$ and $D>L+2H$. The pore can then fill while a hemisphere remains at each end.

\begin{figure*}[t]
\centering
\includegraphics[width=0.99\textwidth]{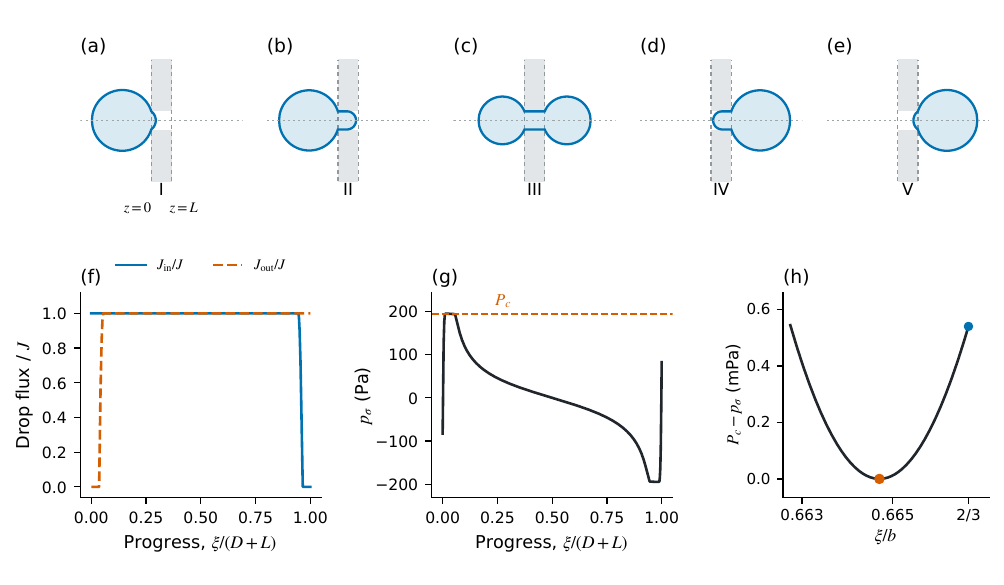}
\caption{Passage of a drop of radius 12~{\fontfamily{ptm}\selectfont\textmu}m through a pore of radius 3.6~{\fontfamily{ptm}\selectfont\textmu}m and length 8~{\fontfamily{ptm}\selectfont\textmu}m with a film fraction of 1\%. (a--e) Cap growth, front translation, full occupancy, rear translation and retraction. Dashed vertical lines mark the apertures. (f) Drop fluxes relative to the reference throughput. The two fluxes coincide during full occupancy. (g) Equivalent capillary load along the path. (h) The gap to the threshold vanishes at the maximum load (orange), just before the leading cap becomes a hemisphere (blue).}
\label{fig:path}
\end{figure*}

The axial coordinate $z$ locates the two fixed apertures. A separate length coordinate $\xi$ tracks the changing shape (Fig.~\ref{fig:path}). Let $J_{\rm in}$ and $J_{\rm out}$ denote the drop volume crossing the inlet and outlet per unit time. We define a reference throughput $J$ from the rate of progress $W$,
\[
 W=\dot{\xi},\qquad J=A_c W.
\]
Which aperture transmits this throughput depends on the stage of passage.

In stage I the leading cap grows at the inlet from a disk to a hemisphere. Its volume is $A_c\xi$. In stage II the hemisphere translates with its base at $z=\xi-H$. The tip reaches the outlet one core radius before the base. For the part of the cap beyond the outlet, integrating the circular slices gives
\begin{align}
 \zeta&=\xi-H+b-L,\qquad 0\le\zeta\le b,\nonumber\\
 V_{\rm out} &= \pi\zeta^2(b-\zeta/3),\nonumber\\
 J_{\rm out} &= \pi(2b\zeta-\zeta^2)W .
 \label{eq:spill}
\end{align}
Here $\zeta$ is the exposed height. Throughout these first two stages the inlet supplies the reference throughput. The difference between the inlet and outlet fluxes accumulates in the pore.

Stage III begins when the base reaches the outlet. One hemisphere is already outside. While the core spans the pore, the two fluxes are equal and the downstream volume grows according to
\[
 V_{\rm out}=A_c(\xi-L),\qquad L+H\le\xi\le D-H .
\]
In stage IV the rear hemisphere translates through the pore. In stage V it retracts to a disk at the outlet. These two stages mirror the first two, with the apertures interchanged. The length of the cylindrical core through all five stages is
\begin{equation}
 \ell=\max\{0,\min(\xi-H,L,D+L-H-\xi)\}.
 \label{eq:s}
\end{equation}

For a pinned cap of height $y$, the volume, area and inverse radius of curvature follow from spherical geometry,
\[
 V=\frac{\pi y(3b^2+y^2)}{6},\quad
 A_{\rm cap}=\pi(b^2+y^2),\quad
 \kappa=\frac{2y}{b^2+y^2}.
\]
The derivative of cap area with respect to volume is twice the inverse radius. When a hemisphere translates, the changing cylinder contributes the same area change per unit volume. The total interfacial area $A$ therefore obeys
\begin{equation}
 \frac{dA}{d\xi}=2A_c\Delta\kappa,\qquad
 \Delta\kappa=\kappa_{\rm front}-\kappa_{\rm rear}.
 \label{eq:area}
\end{equation}

\subsection{Flow through the core, film and openings}

In the developed cylindrical segment the pressure falls at the same rate $G$ per unit length in both liquids. No slip at the wall and continuity of velocity and tangential stress at the interface give the outer and inner velocities at radial position $\rho$,
\begin{align}
 u_o(\rho)&=\frac{G(r^2-\rho^2)}{4\eta_0},\nonumber\\
 u_d(\rho)&=\frac{G(r^2-b^2)}{4\eta_0}+\frac{G(b^2-\rho^2)}{4\eta_d}.
\end{align}
Integrating across each phase gives the drop and film mobilities,
\begin{align}
 K_d &= \frac{\pi b^4}{8\eta_d}+\frac{\pi b^2(r^2-b^2)}{4\eta_0},\nonumber\\
 K_o &= \frac{\pi(r^2-b^2)^2}{8\eta_0}.
 \label{eq:mob}
\end{align}
The developed core carries the reference throughput. The film adds to the total volume flow rate $Q$,
\[
 J=K_dG,\qquad Q=cJ,\qquad c=1+K_o/K_d.
\]
At the side of the core, the interfacial speed $U_s$ equals the outer profile evaluated at the core radius. Its ratio to the mean core speed depends on the viscosity ratio $\lambda$,
\begin{equation}
 \frac{U_s}{W}=\frac{2\lambda(r^2-b^2)}{b^2+2\lambda(r^2-b^2)},
 \qquad \lambda=\eta_d/\eta_0 .
 \label{eq:speed}
\end{equation}

A translating hemisphere moves at speed $W$. While a cap grows at a fixed aperture, the same symbol measures volume added per unit core area. Steady long-drop theory uses translation relative to the wall to define the capillary number~\cite{bretherton1961,hodges2004,balestra2018}. A finite pore poses a further problem. Changes in film thickness store or release liquid. For a uniform core whose radius changes during full occupancy, volume conservation requires
\[
 J_{\rm in}-J_{\rm out}=L\,dA_c/dt .
\]
We prescribe a uniform thickness for each passage. In the reference calculations it stays fixed across pressures in a given pore. To test this assumption we also assign a thickness to each pressure setting using the speed at full occupancy.

We extend the developed flow ratio to the entire passage. Even when the cylindrical segment vanishes, this constraint ties the total flow to the rate of advance. It suppresses independent leakage at stall.

The developed cylinder dissipates power $G\ell Q$. We approximate the rest of the pore by a circular tube carrying the outer liquid. This approximation includes the length occupied by a moving cap and leaves flow inside the cap unresolved.

Flow converges at the inlet and spreads out at the outlet. The Stokes resistance of a circular aperture of radius $a$ in a wall of negligible thickness is $3\eta/a^3$ for a single liquid of viscosity $\eta$~\cite{sampson1891,dagan1982}. Symmetry assigns half to each side. We use a half-resistance as the scale for each opening, with the carrier term acting on $Q$ and the drop term on $J$.

Both liquids can dissipate energy near an opening. A transit time integrates these losses over the entire passage. We therefore take a single drop opening at the inlet as the reference and treat its coefficient $\chi$ as unknown. We test this convention in free-interface simulations. With the coefficient set to unity, we infer viscosity from two times. With viscosity and film thickness supplied, we infer the coefficient from each time.

The reference drop term acts until the trailing hemisphere enters the pore. The carrier term acts at the outlet throughout. For stages I to III the resistance per unit squared drop throughput is
\begin{equation}
 \mathcal R_{\rm I\text{--}III}(\ell)=\frac{c\ell}{K_d}
 +c^2\left[\frac{8\eta_0(L-\ell)}{\pi r^4}+\frac{3\eta_0}{2r^3}\right]
 +\chi\frac{3\eta_d}{2b^3}.
 \label{eq:resistance}
\end{equation}
During stages IV and V we count the carrier at both openings,
\begin{equation}
 \mathcal R_{\rm IV,V}(\ell)=\frac{c\ell}{K_d}
 +c^2\left[\frac{8\eta_0(L-\ell)}{\pi r^4}+\frac{3\eta_0}{r^3}\right].
 \label{eq:full}
\end{equation}
Prescribing mirror-image cap motions forces equal dissipation in the two outer caps at mid-passage in Stokes flow (Section~S4). A freely moving interface need not satisfy this symmetry. An axial force balance bounds the mean traction at the outlet but leaves the dissipation undetermined (Section~S1.2). We therefore test how the inference changes with the treatment of the outlet (Section~S2.2).

In our earlier circular-pore theory, eqn (16) of Tang \emph{et al.} assigns one opening to each liquid during full occupancy with a finite film~\cite{tang2023}. The separate zero-film, low-tension approximation in their eqns (26)--(29) contains the coefficient for two drop ends. Equation (17) of Borbas \emph{et al.} includes both drop ends in the Roscoe resistance of a slit with a finite film~\cite{borbas2023}. Tang and colleagues omitted the cap formation and retraction times in their eqn (20). We integrate all five stages for each choice of opening terms. Setting $h=0$ gives a sealed limit that omits moving contact lines.

\subsection{Pressure work and transit time}

Pressure work supplies the change in interfacial energy and the viscous loss. Using eqn~\eqref{eq:area} on the advancing branch gives
\[
 \Delta P\,Q=\sigma\dot A+\mathcal R J^2,\qquad
 \mathcal R J=c\,\Delta P-2\sigma\Delta\kappa.
\]
Here $\mathcal R$ follows eqn~\eqref{eq:resistance} or \eqref{eq:full} according to the stage. We define the equivalent capillary load and resistance weight by
\begin{equation}
 p_\sigma(\xi)=\frac{2\sigma\Delta\kappa}{c},\qquad
 w(\xi)=\frac{A_c\mathcal R}{c}.
\end{equation}
The transit time $T$ and critical pressure drop $P_c$ are
\begin{equation}
 T=\int_0^{D+L}\frac{w(\xi)}{\Delta P-p_\sigma(\xi)}\,d\xi,\qquad
 P_c=\max_{\xi}p_\sigma(\xi).
 \label{eq:time}
\end{equation}
Passage requires the applied pressure drop to exceed the largest load along the path. We compare the maximum during cap formation with the load at departure (Supplementary Information, Section~S1.1). The factor $1/c$ in the threshold comes from the pressure work per unit drop volume as the drop approaches rest. A static balance would equate the pressure difference across the interfaces to twice the tension times the curvature difference. Leakage past a stalled drop changes the threshold. We use finite transit times only above the threshold of the specified model.

For comparisons across simulations we use the nominal pressure scale $P_{c,0}=2\sigma(1/r-1/R_d)$. It uses the pore radius and can be calculated without a film measurement. We retain the threshold $P_c$ of eqn~\eqref{eq:time} to decide whether the model predicts passage. The two scales can differ appreciably for a thick film.

\subsection{Simulated transit times and inference}

We calculate synthetic transit times at several pressure drops in each pore. A setting specifies the pore radius, pore length and pressure drop. The pressure drop across the pore and its access regions stays constant during each passage and varies only between passages. Each simulated drop starts every passage in the same mechanical state. The pressure drop and the pore dimensions are inputs, with a common pressure calibration error in the noisy fits.

The reference drop has radius 15~\textmu m, tension 0.5~mN/m and viscosity 0.2~Pa\,s. The carrier viscosity is 1~mPa\,s. We also use a 12~\textmu m drop to illustrate the stages of passage in Fig.~\ref{fig:path}. The resulting viscosity ratio of 200 defines our reference case for studying lubrication. The reference pore has radius 5.2~\textmu m and length 8~\textmu m. A film occupying 1\% of its radius is 52~nm thick. Using the midpoint speeds for this fraction in Bretherton's long-bubble law gives fractions of 6.7 to 13.1\% across the three pores at 3600~Pa (Section~S1.2). We therefore also report how the main contrasts change for film fractions up to 10\%.

To compare two choices of second pore, we simulate two pressure settings in each pore (Table~\ref{tab:settings}). We match the pressures, repeat counts and random errors across the two designs. Within each design the two pores share the upper pressure of 3600~Pa. The lower settings differ to allow passage in the narrow pore. Each data set contains 29 timings, one independent size reading and a pressure calibration. This comparison fixes the number of passages. Elapsed times can differ.

\begin{table}[!tb]
\caption{Pores and pressure settings for the paired comparison. Each design uses the reference pore and one of the two alternatives. Counts in parentheses give the number of passages.}
\label{tab:settings}
\centering\small
\setlength{\tabcolsep}{2pt}
\begin{tabular*}{\columnwidth}{@{\extracolsep{\fill}}lrrr@{}}
\toprule
Pore & Radius (\textmu m) & Length (\textmu m) & Pressure drop (Pa)\\
\midrule
Reference (1) & 5.2 & 8 & 150 (5), 3600 (8)\\
Narrow (2) & 2.4 & 8 & 400 (12), 3600 (4)\\
Long (3) & 5.2 & 16 & 400 (12), 3600 (4)\\
\bottomrule
\end{tabular*}
\end{table}

We consider three ways to relate the films. In the first, the film occupies the same fraction of each pore radius. In the second, its absolute thickness is the same in both pores. These two assumptions coincide for the two lengths. In the third, each pore has a separate unknown thickness. We fit tension, viscosity, size, pressure gain and the film parameters jointly. We first examine the information available after calibration by using a known unit coefficient. We then relax this assumption.

We model independent Gaussian errors in natural log time with standard deviation 0.05. One log pressure gain $g$ applies to all readings in a data set. We simulate an independent calibration reading $g_m$ with standard deviation 0.003. At setting $i$ we average the simulated log times of $n_i$ passages to obtain $\bar y_i$. Let $R_m$ denote the independently observed radius. We minimise the score
\begin{equation}
 \begin{aligned}
 S={}&\sum_i n_i\left[\frac{\ln T_i(\Delta P_i e^g)-\bar y_i}{0.05}\right]^2\\
 &+\left(\frac{g-g_m}{0.003}\right)^2
 +\left[\frac{\ln(R_d/R_m)}{0.01}\right]^2 .
 \end{aligned}
 \label{eq:fit}
\end{equation}
The log radius reading has a standard deviation of 0.01. All logarithms use fixed SI reference units. Repeats improve each mean but leave the number of distinct settings unchanged. Thus four mean times and two auxiliary readings give six observations for five parameters with a shared film law and six with independent films.

We estimate local precision from the sensitivity of the predicted times to the fitted parameters~\cite{gutenkunst2007,transtrum2011}. We form a sensitivity matrix $X$ by differentiating log times with respect to log properties and the log gain at fixed nominal pressure drops. We scale each row by the reciprocal standard error of its mean and append similarly scaled rows for independent measurements. When the columns are independent, the local standard deviation of log viscosity is
\[
 {\rm SD}(\ln\eta_d)=
 \sqrt{\left[(X^{\mathsf T}X)^{-1}\right]_{\ln\eta_d,\ln\eta_d}} .
\]
Full column rank gives local uniqueness for exact observations. It leaves open the possibility of another solution further away. If changes in the other parameters can offset a change in viscosity to first order, this linear estimate of precision fails. Even with full rank, a weak sensitivity can give a large standard deviation. We therefore also fit the nonlinear model to simulated data.

We quantify viscosity error by the natural logarithm of the ratio of fitted to input viscosity. We compare its root mean square over 256 simulated data sets with the local standard deviation. Fitting noiseless means under a different film assumption isolates the error due to that assumption.

\subsection{Testing the assumptions behind the fit}

Starting with the reference and narrower pores, we use a single extra passage at 400~Pa in one of three locations. The reference pore adds a pressure setting. An intermediate radius of 3.6~\textmu m at the original length adds a third radius. A pore twice as long as the reference pore adds a second length. Each alternative uses the same 29 original timings and the same additional timing error.

We first predict the extra time from a two-pore fit with all parameters held fixed. We then refit the noisy data, allowing a separate thickness for each distinct radius. We require the two pores of equal radius to share a thickness. The ratio of the two film thicknesses at the original length is now an output of the fit. To isolate the information from the two lengths, we also remove all narrow-pore timings from the three-pore fit. This leaves the 13 reference timings and the single passage in the longer pore, with the same size and pressure readings.

We also compare three allocations of 30 passages. The long pore receives one passage at 400~Pa, one at 3600~Pa, or one at 400~Pa and four at 3600~Pa. For the last allocation we move four high-pressure timings from the reference pore. The narrow pore retains its 16 timings. This design tests how the pressure chosen for the extra measurement affects the ability to detect a speed-dependent film.

Finally, we impose a series of viscosities and minimise the score over the remaining parameters with $\chi$ fixed or free. To test whether changing size separates viscosity from $\chi$, we use the fitted properties to predict the times of smaller drops without refitting.

\subsection{Use of AI tools}\label{sec:ai}
We used the AI tools listed in the Acknowledgements to help derive and check the model equations, examine the assumptions behind the fits and test the code for inferring viscosity from simulated transit times.

\begin{figure*}[t]
\centering
\includegraphics[width=0.99\textwidth]{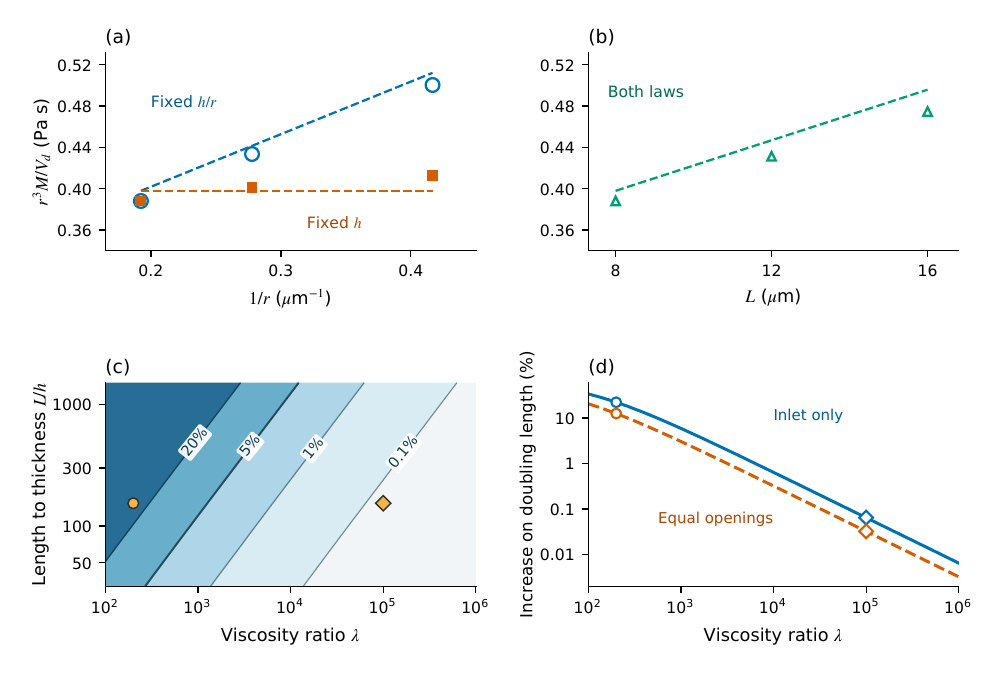}
\caption{The roles of geometry and viscosity. (a,b) Full normalised resistance (symbols) and thin-film approximation (dashed lines) at a viscosity ratio of 200. (a) Radius varies at fixed length, with a film fraction of 1\% (circles) or thickness of 52~nm (squares). (b) Length varies at fixed radius and thickness. (c) Ratio of the integrated core and drop opening terms in the reference pore. Darker shading indicates a larger ratio. (d) Increase in the full coefficient on doubling the length at a film fraction of 1\%. The curves compare the inlet model and the equal-opening assumption. In (c,d), circles and diamonds mark viscosity ratios of 200 and $10^5$ at the reference film fraction.}
\label{fig:profile}
\end{figure*}

\section{Results}

\subsection{What does a transit time measure?}

The two drops in Fig.~\ref{fig:pair} illustrate how much a single pore can conceal. The second drop is 25\% less viscous, its film is 21.4~nm thick instead of 52~nm and its tension is 1.65\% higher. The times match at 150 and 900~Pa and differ by 0.098\% at 520~Pa. Changing the geometry separates the predictions. Doubling the length gives a 16\% difference at 520~Pa. Narrowing the pore gives a difference that depends on how the films change with radius (Fig.~\ref{fig:pair}c,d).

Even three exact times need not identify viscosity globally. With a wider range of films, a second numerical solution for drop 1 gives all three times to numerical precision at a viscosity 10.3\% higher. The two solutions are locally isolated. The second has a film fraction of 6.03\%, beyond the standard 5\% limit (Section~S3.1).

At high pressure a transit time mainly measures the integrated viscous resistance of the passage. For a fixed path and film, write $\psi=p_\sigma/\Delta P$, $M=\int w\,d\xi$ and $M_1=\int w p_\sigma\,d\xi$, with all integrals over the path in eqn~\eqref{eq:time}. Splitting the integrand gives
\begin{equation}
 \Delta P\,T=M+\frac{M_1}{\Delta P}
 +\int_0^{D+L}\frac{w \psi^2}{1-\psi}\,d\xi .
 \label{eq:even}
\end{equation}
Reflection of the shape reverses the capillary load. The inlet and outlet generally offer different resistances, so the first moment $M_1$ need not vanish. Since $|\psi|\le P_c/\Delta P$, the last integral divided by $\Delta P\,T$ is a weighted mean of $\psi^2$ bounded by
\begin{equation}
 0\le 1-\frac{M+M_1/\Delta P}{\Delta P\,T}
 \le \left(\frac{P_c}{\Delta P}\right)^2 .
 \label{eq:bound}
\end{equation}
At ten times threshold the two terms together give the model time to within 1\%. For the reference pore the error falls from 0.67\% with $M$ alone to 0.21\% with both terms. The equal-opening comparison has mirror symmetry and $M_1=0$. The bound then holds for $M$ alone.

To see how drop size enters $M$, write eqn~\eqref{eq:resistance} as $a_0+a_1\ell$. When the trailing hemisphere enters the pore, the replacement of a drop term by a carrier term subtracts
\[
 \delta=\frac{3\chi\eta_d}{2b^3}-\frac{3c^2\eta_0}{2r^3}
\]
from this resistance. The final two stages cover a distance $L+H$ in the volume coordinate. The integral of the cylindrical length over the entire path is $L(D-2H)$. Hence
\begin{equation}
 M=\frac{A_c}{c}\big[a_0(D+L)+a_1L(D-2H)-\delta(L+H)\big].
 \label{eq:combination}
\end{equation}
At a fixed pore geometry, film fraction and opening coefficient, this coefficient varies linearly with drop volume. The slope is the resistance during full occupancy divided by $c$. Viscosity determines the slope and intercept. Transit times at several high pressures in one pore therefore constrain size and viscosity mainly to a single curve. With size known, one scalar still has to constrain both viscosity and film thickness. All high pressures probe the same coefficient at leading order. This loss of information applies to the limiting observable $M$. The finite-pressure times also depend on how the resistance is distributed along the path.

How sensitive is transit time to interfacial tension at high pressure? At fixed film thickness, differentiation of eqn~\eqref{eq:time} gives
\begin{equation}
 \frac{\partial\ln T}{\partial\ln\sigma}
 =\left\langle\frac{\psi}{1-\psi}\right\rangle_T,\qquad
 \left|\frac{\partial\ln T}{\partial\ln\sigma}\right|
 \le\frac{P_c}{\Delta P-P_c}.
 \label{eq:tension}
\end{equation}
The average weights each interval by the time spent there. As the pressure rises, the response to tension weakens. Near threshold tension has a larger effect, but so do pressure errors.

Close to threshold the time also becomes sensitive to leakage. For the reference drop, replacing the pressure work of the prescribed flow by a static pressure balance raises the threshold by 0.9\% for a 1\% film and by 11.6\% for a 10\% film (Section~S2.4).

\begin{figure*}[t]
\centering
\includegraphics[width=0.99\textwidth]{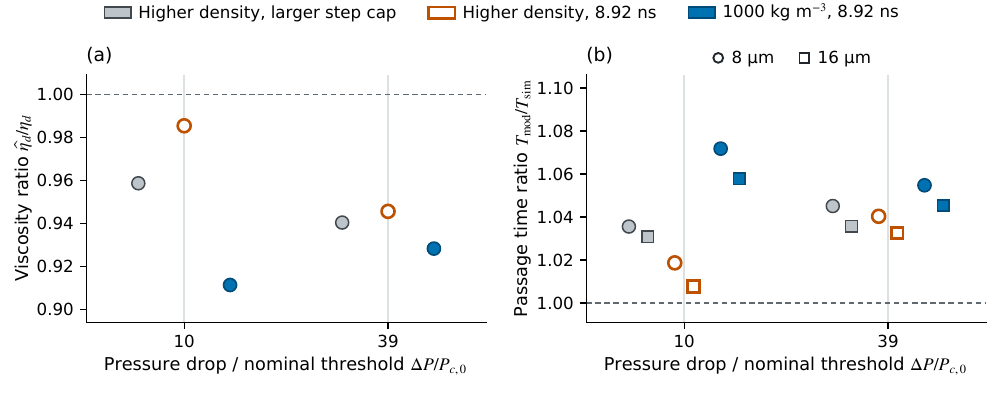}
\caption{Two tests of the inlet model for freely deforming drops. (a) Viscosity inferred from two transit times with a common unknown film thickness, relative to the input viscosity. (b) Transit time predicted with the input viscosity and each simulated film thickness, relative to the simulated time. Both tests set the inlet coefficient to unity. Dashed lines mark exact agreement. At 10 and 39 times the nominal threshold, the higher densities were 8000 and 2000~kg/m$^3$ and the larger time step limits were 25.23 and 12.62~ns, respectively. Symbols at each pressure are offset for clarity.}
\label{fig:calibration}
\end{figure*}

\subsection{How two lengths separate wall and opening resistance}\label{sec:twoLengths}

A length comparison would isolate the opening loss if the resistance varied linearly with pore length. How close is a finite drop to this limit? We normalise the coefficient by the drop volume and remove the inverse cube of the pore radius. Write
\[
 Z=\frac{r^3M}{V_d},\qquad
 E_d=\frac{3\chi\eta_d}{2c(1-f)^3},\qquad
 E_0=\frac{3c\eta_0}{2}.
\]
Here $E_d$ and $E_0$ are the drop and carrier opening terms. Substituting the resistance in eqn~\eqref{eq:combination} gives the exact length dependence for the prescribed path,
\[
 \begin{aligned}
 Z(L)={}&E_d\left(1-\frac{H}{D}\right)+E_0\left(1+\frac{2L+H}{D}\right)\\
   &+\frac{r^3L}{K_d}\left(1-\frac{2H}{D}\right)
   +\frac{8c\eta_0L(L+2H)}{\pi rD}.
 \end{aligned}
\]
The drop opening term does not depend on pore length. It acts at the inlet until the trailing hemisphere arrives, a distance $D-H$ along the path. The carrier term acts at the outlet throughout and at the inlet over the last $L+H$. The third term comes from the developed core and film. The last accounts for carrier flow through the rest of the pore and introduces a quadratic dependence on length.

If both openings contribute, each drop term acts over the same distance $D-H$. The integral for each end stays independent of length if its resistance depends only on the volume outside that end and on unchanged local conditions. Subtracting two lengths then removes both drop terms, even when they differ in magnitude.

For a sufficiently long drop the terms containing the inverse drop length are small. In a thin film, motion of the interface can dominate the drop mobility. In this limit
\[
 f\ll1,\quad 4\lambda f\gg1,\qquad
 K_d\simeq\frac{\pi h r^3}{2\eta_0},\quad c\simeq1 .
\]
For an opening coefficient of order unity the carrier opening term is then small compared with the drop term. To leading order, pore $i$ gives
\begin{equation}
 Z_i
 \simeq\frac{3}{2}\chi\eta_d+
 \frac{2\eta_0}{\pi}\frac{L_i}{h_i}.
 \label{eq:scaling}
\end{equation}
Independent sizing sets the volume scale. In eqn~\eqref{eq:scaling}, multiplying the viscosity by a positive constant and dividing the common opening coefficient by the same constant leaves every $Z_i$ unchanged. The two parameters are therefore structurally unidentifiable separately in this approximation, even with exact coefficients for many pores. The full model also contains viscosity in the core mobility and film thickness in the opening term through the core radius.

At one radius, suppose that two lengths $L_1$ and $L_3$ share a thickness $h$ and a coefficient $\chi$. The slope of $Z$ against $L$ gives the wall resistance per unit length. Extrapolating to zero length gives
\begin{equation}
 \frac{3}{2}\chi\eta_d\simeq
 \frac{L_3 Z_1-L_1 Z_3}{L_3-L_1}.
 \label{eq:intercept}
\end{equation}
If both openings contribute, $\chi$ represents the sum of their coefficients at this order. A short interval between lengths amplifies uncertainty in the intercept. Measurements over the same pressures let us compare the two lengths at a common driving pressure and check whether $\Delta P\,T$ has reached a plateau in each pore.

Doubling the length raises the full high-pressure coefficient by 22.3\% for the reference drop and film (Fig.~\ref{fig:profile}b,d). How much a change of radius adds depends on the films. If they occupy the same fraction of the two radii, the wall term in eqn~\eqref{eq:scaling} varies as $L/r$. If they have the same absolute thickness, two radii at the same length give identical $Z$ at leading order. In the full model, narrowing the reference pore raises $Z$ by 29.0\% for equal fractions and 6.3\% for equal thicknesses (Fig.~\ref{fig:profile}a). This ordering reverses for thicker films (Section~S2.1).

How much of the resistance comes from the wall? Dividing the wall term by the opening term in eqn~\eqref{eq:scaling} gives
\[
 \frac{\text{wall term}}{\text{opening term}}=
 \frac{4}{3\pi\chi\lambda}\frac{L}{h}.
\]
For the reference pore the ratio of the integrated core and drop opening terms falls from 29\% at a viscosity ratio of 200 to 0.064\% at $10^5$ (Fig.~\ref{fig:profile}c). The extra resistance from increasing length becomes hard to resolve at high drop viscosity.

\paragraph*{What do two simulated times tell us about viscosity?}
We tested the length comparison on freely deforming drops in volume-of-fluid simulations~\cite{popinet2009}. A drop of radius 10~\textmu m crossed pores of radius 5.2~\textmu m. The drop was 25 times as viscous as the carrier, and wall repulsion maintained a liquid film. We supplied the drop size, tension and pressure drop, set the inlet coefficient to unity and fitted the full model to the transit times in pores 8 and 16~\textmu m long. The fit assigned one unknown film thickness to both pores.

With both liquids at a density of 1000~kg/m$^3$, the mean film was about 18\% thicker in the longer pore at both pressures. Fitting a common thickness to the two times returned 91.1\% of the input viscosity at ten times the nominal threshold and 92.8\% at 39 times the threshold (Fig.~\ref{fig:calibration}a).

\begin{figure*}[t]
\centering
\includegraphics[width=0.99\textwidth]{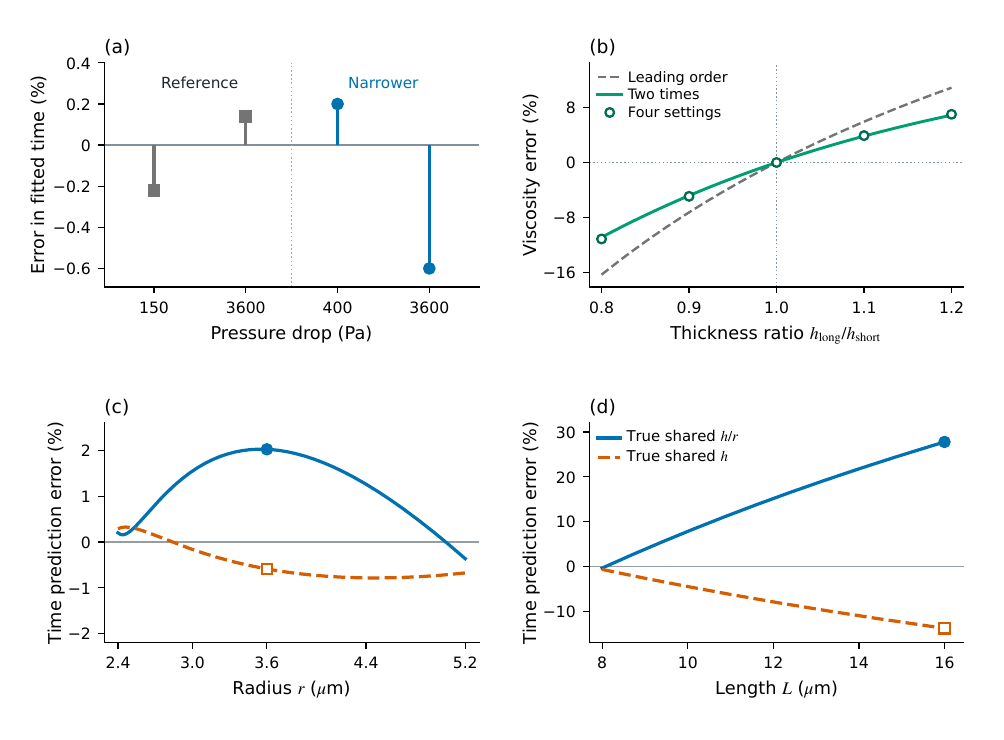}
\caption{Consequences of an incorrect film assumption. (a) Errors in the four fitted times when films with equal fractions are assigned a common thickness. (b) Viscosity error when films of different thicknesses in two lengths are assumed equal. The dashed curve gives eqn~\eqref{eq:bias}. The solid curve uses two times at 520~Pa with known size and tension. Symbols use all four settings. (c,d) Prediction errors at 400~Pa after fitting the other law to two radii without noise. We vary radius at a length of 8~{\fontfamily{ptm}\selectfont\textmu}m in (c) and length at a radius of 5.2~{\fontfamily{ptm}\selectfont\textmu}m in (d). Symbols mark the intermediate radius and the doubled length. The vertical scales differ.}
\label{fig:mismatch}
\end{figure*}

Why did both fits underestimate viscosity? To isolate the effect of unequal films, we generated model times with the simulated mean film thickness in each pore and a unit inlet coefficient. Fitting a common thickness to these times with the same coefficient recovered 99.9\% of the input viscosity at the lower pressure and 99.6\% at the higher pressure. A thicker film reduces wall resistance but narrows the liquid core and increases the inlet loss. These effects nearly cancel in the viscosity estimate here.

With the input viscosity and the simulated films, the model with a unit inlet coefficient overestimated all four simulated times (Fig.~\ref{fig:calibration}b). Matching each time separately gave nearly the same coefficient for both lengths, about 0.91 at the lower pressure and 0.93 at the higher pressure. At each pressure, the viscosity inferred from two times closely tracked the product of the opening coefficient and the input viscosity.

The two simulations at each pressure shared the same wall repulsion, but the repulsion differed between pressures. The comparison therefore cannot isolate the effect of pressure. Section~S5.2 separates the effects of time step and numerical density on the estimates.

\subsection{How a fit at two radii can hide a viscosity error}\label{sec:second}

We first fitted the same film law used to generate each noisy data set. At equal film fractions the narrower second pore gave a slightly smaller root mean squared error in log viscosity than the longer one (Table~\ref{tab:fits}). With a common thickness the error for the radius pair doubled and the two lengths gave the smaller error. The difference in precision also depends on the assumed coefficients (Section~S4.3).

The local sensitivity predicted the error well for two lengths with a shared film. For the radius pair with a common thickness, it overestimated the error by a factor of about 3.5. The score rose more steeply away from its minimum than the local quadratic approximation predicted (Fig.~S1). When the two films varied independently, many estimates reached a bound.

\begin{table}[!b]
\caption{Precision of the two-pore designs in Table~\ref{tab:settings}. SD is the local standard deviation of log viscosity. RMSE and bias are the root mean squared and mean signed log errors over 256 trials with the standard film bounds. The last columns count trials reaching a film bound. The standard and wide ranges of film fraction are 0.001 to 0.05 and 0.0001 to 0.10, respectively. The two shared laws coincide at a common radius.}
\label{tab:fits}
\centering\small
\setlength{\tabcolsep}{1.25pt}
\begin{tabular*}{\columnwidth}{@{\extracolsep{\fill}}llrrrrr@{}}
\toprule
Pore & Film & SD & RMSE & Bias & Std. & Wide\\
\midrule
Narrow & Fraction & 0.051 & 0.048 & 0.0001 & 0 & 0\\
 & Thickness & 0.335 & 0.097 & 0.0044 & 0 & 0\\
 & Separate & 1.376 & 0.488 & $-0.2668$ & 190 & 166\\
Long & Shared & 0.057 & 0.054 & $-0.0014$ & 0 & 0\\
 & Separate & 1.888 & 0.513 & $-0.2819$ & 97 & 91\\
\bottomrule
\end{tabular*}
\end{table}

\begin{figure*}[t]
\centering
\includegraphics[width=0.99\textwidth]{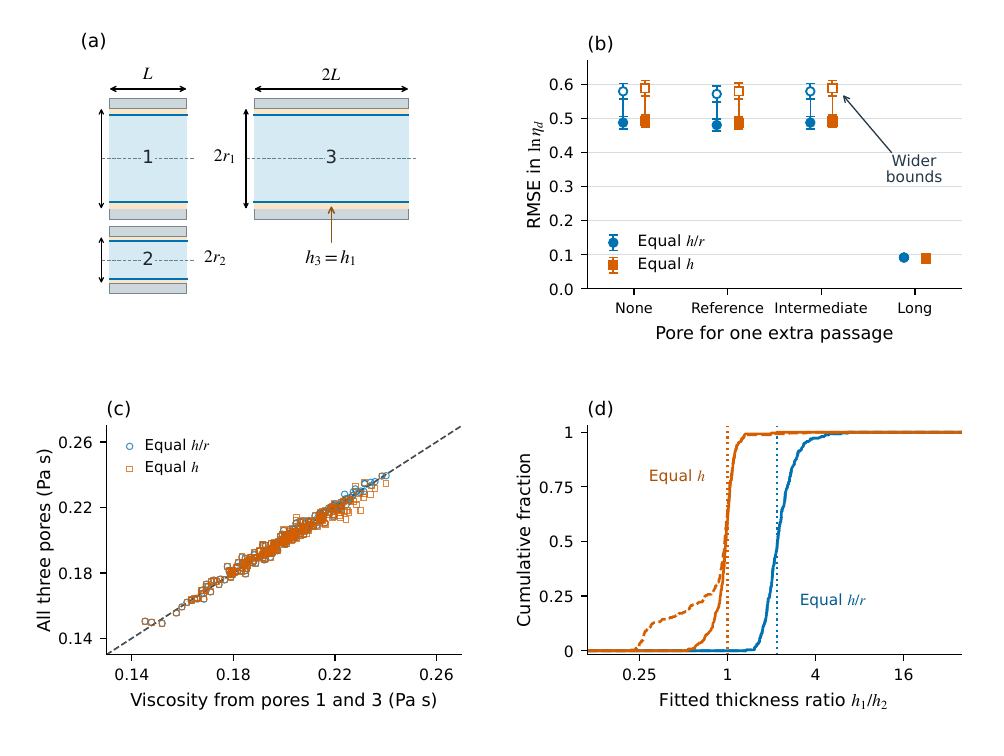}
\caption{Estimating viscosity with one unknown film thickness per radius. (a) Axial sections of the reference, narrow and long pores. The films are enlarged for clarity. (b) Root mean squared error in log viscosity over 256 paired simulations. Filled and open symbols use the standard and wider film bounds, respectively. They overlap for the long pore. Bars give one Monte Carlo standard error. (c) Paired estimates with and without the narrow pore under standard bounds. The dashed line marks equality. (d) Cumulative distributions of the fitted thickness ratio. Vertical lines mark the input ratios. Solid and dashed curves use standard and wider bounds. Colours in (b--d) denote the generating law.}
\label{fig:third}
\end{figure*}

\paragraph*{An incorrect film law.}

The preceding comparison assumes that we know how the two films are related. We tested the consequence of choosing the wrong relation by fitting the four noiseless times for the radius pair. We gave the reference pore a film of 52~nm and the narrower pore a film of 24~nm. Both films occupy 1\% of the radius.

Fitting a single thickness gave 10.2~nm in both pores. The four fitted times differed from the inputs by at most 0.61\% (Fig.~\ref{fig:mismatch}a). Yet the inferred viscosity fell from 0.200 to 0.110~Pa\,s. The thinner films increased wall resistance. A lower viscosity compensated by reducing the inlet loss.

How can a constant thickness mimic a film that thins in the narrow pore? The fitted mobility parameter $4\lambda f$ ranges from 0.87 to 1.88. Internal shear then makes the normalised resistance depend on radius even when thickness stays fixed (Section~S2.2). Removing internal shear from both generation and fitting reversed the sign of the viscosity error and gave a poorer fit to the four times.

A comparison of the reference and long pores avoids a law linking thickness to radius. It still depends on how the film develops along the pore. Let $q$ be the true ratio of film thickness in the longer pore to that in the shorter one. Denote the opening and wall terms for the short pore by
\[
 m_e=\tfrac32\chi\eta_d,\qquad
 m_w=\frac{2\eta_0 L_1}{\pi h_1}.
\]
The wall term in the longer pore changes with length and with thickness. From eqn~\eqref{eq:scaling},
\[
 Z_1\simeq m_e+m_w,\qquad
 Z_3\simeq m_e+2m_w/q .
\]
If we assume equal thicknesses, the inferred opening term is twice the first coefficient minus the second. For known opening losses and a positive fitted wall term this gives
\begin{equation}
 \frac{\widehat{\eta}_d-\eta_d}{\eta_d}
 \simeq \frac{2m_w}{m_e}\left(1-\frac{1}{q}\right).
 \label{eq:bias}
\end{equation}
This thin-film approximation neglects the dependence of the inlet loss on film thickness. In this limit, a thinner film in the long pore makes the wall contribution appear larger and the inferred viscosity smaller.

We fitted two times at 520~Pa with known size and tension and then fitted all four settings with a size reading (Fig.~\ref{fig:mismatch}b). A 20\% thinner film in the long pore led to viscosity underestimates of 10.9\% and 11.1\%, respectively. The leading approximation gives the direction of the error but overstates its magnitude.

Can one extra passage reveal the compensation in the two-radius fit? With all fitted parameters held fixed, the predicted time at 400~Pa was 2.0\% too long at the intermediate radius. In the long pore it was 160~ms for a simulated time of 125~ms, an error of 27.8\% (Fig.~\ref{fig:mismatch}c,d).

Across four treatments of the outlet, using the same treatment to generate and fit the times, the two-radius fit underestimated viscosity by 28 to 46\% (Section~S2.2). The long-pore prediction was 22 to 28\% too long. The intermediate radius could also reveal the error. When we capped the outlet contribution at the pressure scale set by surface tension, the intermediate-radius error changed from $+2.0$\% to $-15.9$\%.

How large an underestimate could a close fit conceal? We varied the input viscosity and film thickness and used the rise in $M$ on doubling the length as an observable measure of sensitivity to length. A larger wall contribution allows a larger error in that term to be offset by the fitted viscosity. For rises of 1\%, 5\% and 20\%, the largest viscosity underestimates among fits with $S<3.5$ were 14\%, 32\% and 46\%, respectively (Fig.~S2). These sample maxima include secondary minima and depend on the permitted thicknesses. We tested only the two radii and settings in Table~\ref{tab:settings} with equal fractions used to generate the times and equal thicknesses assumed in the fit.

\begin{table*}[!t]
\caption{Fitting one constant thickness per radius to 30 passages generated with speed-dependent films. The reference and narrow pores share an upper pressure of 3600~Pa. The two counts specify the long-pore allocation. Fitted tension and thicknesses, signed viscosity error, maximum absolute time error and score use noiseless inputs. The final column counts noisy fits exceeding the 95th percentile of the corresponding fixed-film control.}
\label{tab:pressure}
\centering\small
\setlength{\tabcolsep}{2.2pt}
\begin{tabular*}{\textwidth}{@{\extracolsep{\fill}}rrrrrrrrr@{}}
\toprule
\multicolumn{2}{c}{Long-pore counts} & $\sigma$ & $h_1$ & $h_2$ & Viscosity error & Max. time error & Score & Count\\
\cmidrule(lr){1-2}
400 Pa & 3600 Pa & (mN/m) & (nm) & (nm) & (\%) & (\%) & $S$ & of 256\\
\midrule
1 & 0 & 0.566 & 12.5 & 14.2 & $-49.1$ & 0.011 & $1.8\times10^{-5}$ & 8\\
0 & 1 & 0.566 & 58.2 & 30.9 & $-10.1$ & 9.62 & 12.73 & 247\\
1 & 4 & 0.566 & 57.9 & 29.7 & $-12.5$ & 24.09 & 48.35 & 256\\
\bottomrule
\end{tabular*}
\end{table*}

\begin{figure*}[t]
\centering
\includegraphics[width=0.99\textwidth]{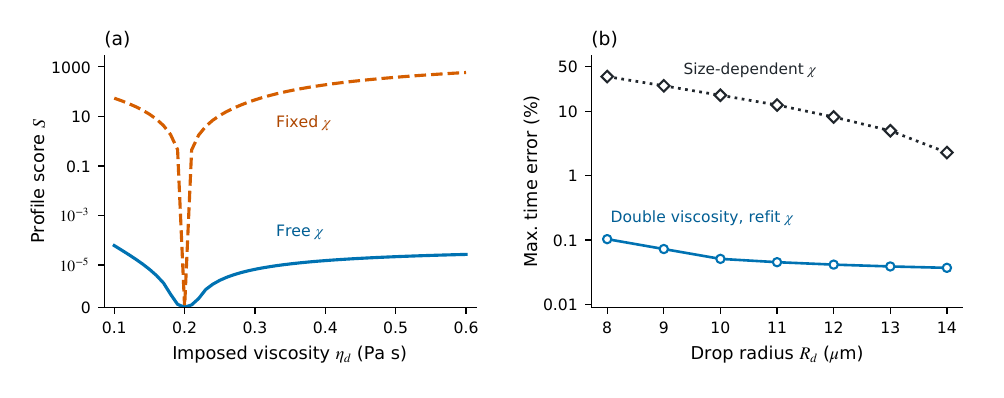}
\caption{What constrains the opening coefficient? (a) Minimum score at each imposed viscosity for the last design in Table~\ref{tab:pressure}, with $\chi$ fixed or fitted. The vertical scale is linear below $10^{-6}$ and logarithmic above. (b) Maximum absolute time error over three pressures for smaller drops excluded from the fit. Circles show the effect of doubling the viscosity and refitting the coefficient and films for a 15~{\fontfamily{ptm}\selectfont\textmu}m drop. Diamonds show the effect of using its coefficient when the true coefficient varies with size as in Fig.~S4b.}
\label{fig:limits}
\end{figure*}

\subsection{At which pressure should the long pore be tested?}\label{sec:pressure}

The preceding test reserved the long-pore time for prediction. We now include it in the fit and allow one unknown thickness per radius (Fig.~\ref{fig:third}a). Pore 2 is narrower than the reference pore (1) and has the same length. Pore 3 retains the reference radius and doubles the length.

Suppose the film retains its thickness when the length doubles and the same opening coefficient applies to all three pores. The difference between the two lengths gives the wall term of the reference pore at leading order. Subtracting this term from the reference resistance leaves the opening term,
\begin{equation}
 \begin{aligned}
 m_w&\simeq Z_3-Z_1,\\
 m_e&\simeq2Z_1-Z_3 .
 \end{aligned}
 \label{eq:partition}
\end{equation}
At this order the two lengths constrain the product of viscosity and the opening coefficient. The narrow pore plays no part in that estimate.

The narrow pore now provides a separate estimate of its wall contribution. At the original length this term varies inversely with thickness. Dividing the two wall terms gives
\begin{equation}
 \frac{h_1}{h_2}\simeq
 \frac{Z_2-m_e}{Z_1-m_e}
 \simeq 1+\frac{Z_2-Z_1}
                   {Z_3-Z_1}.
 \label{eq:third}
\end{equation}
Equal thicknesses give a ratio of one and equal fractions give the ratio of the radii. We would withhold this estimate if the uncertainty interval for $Z_3-Z_1$ included zero or if finite-length, internal-shear or opening corrections were comparable to the wall resistance differences (Sections S2.5 and S3.5).

We tested the roles of the three pores by fitting the full time integral to noisy data. We fixed the opening coefficient at unity and fitted one thickness per radius, regardless of the law used to generate the times.

With only the original length, the root mean squared error in log viscosity was about 0.49 for either generating law (Fig.~\ref{fig:third}b). An extra reference passage changed little. An intermediate radius provided another time but introduced a third unknown film. One passage at 400~Pa in the long pore added a length without adding a film parameter. The error fell to 0.092 for equal fractions and 0.089 for equal thicknesses.

Removing all 16 narrow-pore timings left the viscosity estimates close to those from all three pores (Fig.~\ref{fig:third}c). The remaining 14 timings gave an error of 0.092. The narrow pore supplied information on the thickness ratio. Its median estimate was 2.20 for an input of 2.17 and 0.97 for an input of one (Fig.~\ref{fig:third}d). The lower tail for equal thicknesses extended further when we widened the bounds.

A long-pore time can therefore help estimate viscosity under the assumed film law. Does the same time expose an incorrect dependence of thickness on speed?

We generated times with the film fraction proportional to the two-thirds power of the midpoint speed and kept the film uniform during each passage. This illustrative law draws on steady long-bubble theory~\cite{bretherton1961,hodges2004,balestra2018}. The fit still assumed a fixed thickness at each radius.

With just one long-pore passage at 400~Pa, the fitted viscosity was 49\% too low, yet every fitted time lay within 0.012\% of its input (Table~\ref{tab:pressure}). Moving that one passage to 3600~Pa, a pressure shared by all three pores, exposed a time error of 9.6\%. The number of observations was unchanged.

We compared each noisy score with the 95th percentile of the fixed-film controls for that design. Moving the single passage to the higher pressure raised the count above this cutoff from 8 to 247 of 256 trials. With one low-pressure and four high-pressure passages in the long pore, all 256 scores exceeded the cutoff. These results depend on the speed law and the pressure range (Section~S3.6). A poor fit reveals a failure of the assumptions without identifying which property changed.

\subsection{What remains identifiable when the opening coefficient is unknown?}

The length comparison leaves a product, $\chi\eta_d$, in the leading opening term. Can finite-pressure times separate its factors? We used the last allocation in Table~\ref{tab:pressure} with a fixed film fraction of 1\%. For each imposed viscosity we refitted the remaining parameters to the six noiseless mean times with $\chi$ fixed or free (Fig.~\ref{fig:limits}a).

With the coefficient fixed, doubling the viscosity raised the score to 187. With the coefficient free, the score stayed below 0.0001 over the entire sixfold range of viscosities. The product of viscosity and the opening coefficient varied by less than 0.2\% from its input value.

The six mean times, size and pressure calibration give a sensitivity matrix of full column rank at the reference properties. Internal shear makes the time sensitive to viscosity even at fixed opening resistance. Yet the change in time is too small to separate the two parameters at the assumed precision. This is a practical limit on the finite-pressure fit. The exact ambiguity of eqn~\eqref{eq:scaling} belongs to the leading approximation.

Changing size did little to break this compensation. We doubled viscosity and fitted the coefficient and two films with known tension, size and pressure. We then used the fitted properties of the 15~\textmu m drop to predict times for drops with radii of 8 to 14~\textmu m. All prediction errors stayed below 0.11\% (Fig.~\ref{fig:limits}b).

The predictions were much more sensitive to whether the calibration transferred between sizes. In a separate test we imposed on $\chi$ the fractional size dependence calculated for prescribed shapes (Fig.~S4b). Using the larger drop's coefficient overestimated the times of the 8~\textmu m drop by 33 to 35\%. This test illustrates the effect of a size-dependent coefficient. It does not establish its value for a freely deforming drop.

\section{Discussion}

A length comparison answers two questions. How much does wall friction add to the time, and can the fitted film account for a passage outside the original data? Inferring an absolute viscosity also requires a calibration of the opening loss.

\subsection{Matching the speed in two lengths}

For a given pressure drop a longer pore slows the drop. Could matching the speed help? We considered two passages with size and tension known. At 520~Pa in both pores, our speed law gave a film about 16\% thinner in the longer pore. Fitting a common thickness underestimated viscosity by 8.3\%.

Raising the long-pore pressure drop to 637~Pa matched the midpoint speed in the reference pore at 520~Pa. The prescribed law then gave identical thicknesses and the fit recovered the input viscosity. The times still differed. This comparison uses the known generating properties to choose the pressure. An experiment would need an independent velocity measurement and evidence that the film depends on that speed alone.

The comparison between geometries depends on the film law used in the fit. With a known speed exponent and an unknown prefactor, the local standard deviations of log viscosity were nearly equal for two radii and two lengths. A shared, pressure-independent fraction of 10\% favoured two radii (Section~S3.3).

\subsection{Calibrating the pore geometry and opening losses}\label{sec:calibration}

The comparison requires independent measurements of pore dimensions and the local pressure drop. A common pressure gain cannot account for an error confined to one pore. A long pore 2\% narrower than assumed led to a 10.3\% underestimate of viscosity. A long pore 2\% wider led to an 8.5\% overestimate (Section~S2.3). Both fits reproduced the times closely. With a 1\% prior standard deviation on each radius, length and local pressure drop, the local standard deviation of log viscosity roughly doubles for both designs.

At a film fraction of 1\% the inlet drop term supplies 61 to 77\% of the high-pressure coefficient across the three pores. A common error in the inlet coefficient rescales the inferred viscosity at leading order. Increasing the loss by 10\% in the long pore alone led to a 9.9\% underestimate of viscosity when we fitted the nominal losses. The same perturbation in the narrow pore raised the fitted thickness ratio by 20\% for equal fractions and 43\% for equal thicknesses.

The same compensation can arise from assigning a loss to the wrong part of the passage. We fitted the inlet model to times generated with equal contributions at the two openings. Keeping the coefficient at unity nearly doubled the inferred viscosity. Keeping viscosity known instead gave an effective coefficient of 1.98 to 2.02 (Section~S2.2). Both fits reproduced the times within 1.56\%. A time alone cannot locate the dissipation.

The pressure dependence also matters. In a sensitivity test we added an outlet term limited by a capillary pressure scale and fitted the inlet model. Including both long-pore settings exposed time errors up to 16\%. With just the high-pressure setting in the long pore, the fit passed the score test despite a 9\% viscosity error (Section~S2.2).

At the reference properties, which independent measurement would improve precision more? We compared two additional measurements for the six simulated settings of Fig.~\ref{fig:limits}a. Suppose an independent calibration gives the logarithm of the common opening coefficient with standard error 0.05. The local standard deviation of log viscosity is then 0.090, close to 0.075 for a known coefficient. Measuring both film thicknesses to the same relative precision while leaving the coefficient free gives 1.02. Film measurements constrain wall resistance, but a change in the opening coefficient can still mask a change in viscosity (Section~S3.7).

In micropipette studies a flow model supplied the entry resistance needed to infer viscosity from aspiration rates~\cite{evansyeung1989,tsai1993}. For passage through a pore, the corresponding coefficient may vary with geometry and drop size (Fig.~S4).

The intercept in eqn~\eqref{eq:intercept} assumes one coefficient for both pores. If each pore has its own known coefficient $\chi_i$, the leading terms give
\[
 \frac{3}{2}\eta_d\simeq\frac{2Z_1-Z_3}{2\chi_1-\chi_3},\qquad
 \frac{h_1}{h_2}\simeq
 \frac{Z_2-\tfrac32\chi_2\eta_d}{Z_1-\tfrac32\chi_1\eta_d}.
\]
Both denominators must remain distinguishable from zero within the measurement and model errors. Errors in the inlet coefficients can be particularly costly when the wall terms are small. A coefficient that depends on the unknown film or viscosity must be determined together with them.

\subsection{Interpreting cell transit times}

Reporting an absolute viscosity requires calibration in the same pore with drops of similar size at a similar ratio of pressure drop to threshold. The calibration also depends on how the carrier can bypass the drop. For prescribed shapes in the equal-opening comparison, imposing $Q=cJ$ in the resolved flow increased the fitted viscosity error from 0.5\% to 4.4\% (Section~S4.3).

The definition of exit also affects calibration. In simulations at 3.6~kPa with a viscosity ratio of 200 and no wall repulsion, the near-axis rear marker sometimes jumped several micrometres between samples (Section~S5.3). The exit signal alone cannot establish that the entire drop has cleared the pore.

The viscosity that we infer describes a Newtonian drop with a mobile interface. A membrane or cortex can change both the interfacial mobility and the flow in the film. Tsai \emph{et al.} inferred apparent viscosities of about 50 to 500~Pa\,s from neutrophil aspiration, with lower values at higher pressures~\cite{tsai1993}. We used 100~Pa\,s to examine the effect of this viscosity scale alone. A constant viscosity cannot reproduce the pressure dependence of those data.

At this viscosity the inlet term supplies 99.93\% of the high-pressure coefficient in the reference pore with a 1\% film. Doubling the length raises the coefficient by only 0.065\%. Changing the film fraction to 5\% and lowering viscosity by 8.0\% leaves the reference coefficient unchanged. The six times of the last allocation in Table~\ref{tab:pressure} then change by less than 0.95\%. When the length response is this small, an independent estimate of the core radius and a calibration of the opening resistance become especially important.

The pressures that best constrain the opening resistance can also deform the drop. The drop capillary number $\eta_d W/\sigma$ compares viscous and capillary stresses. At a viscosity ratio of 200 and a film fraction of 1\%, this number exceeds unity halfway through all three passages at ten times the threshold pressure. At that pressure the first two terms in eqn~\eqref{eq:even} reproduce the model time to within 1\%. This bound leaves the shape error unconstrained. During final retraction even the neglect of inertia is questionable. Keeping a drop loss through the last two stages lengthens the reference time at 3600~Pa by 5.1\% (Section~S1.2). Near stall, leakage can even determine whether a drop passes. With the illustrative bypass in Section~S2.4, the reference drop stalls at 150~Pa.

\subsection{Testing a prediction in a third pore}

One could start with drops of known size, viscosity and tension and obtain a calibration for each pore using the measured film thickness. Images at both rims would test the assumed shapes. With a separate set of drops, one could then fit two radii and predict times at the larger radius and twice the length, with no further parameter adjustment. Comparing both lengths over the same pressures would help distinguish a length effect from a change in film with speed. A discrepancy beyond the uncertainty in the prediction and timing would challenge the assumptions about the film and the openings. Agreement alone would leave viscosity unverified.

At several high pressures one could first check whether the product of the local pressure drop and time levels off. If it continues to vary beyond the measurement errors, a single high-pressure resistance cannot describe those passages.

In red-cell experiments, Frank and Hochmuth found that two treatments caused similar delays in a small pore and different delays in a larger one~\cite{frank1988}. Differences in pressure and in how passage was timed limit the comparison to this trend.

For a cell, the comparison requires a stable mechanical state across passages. Guo \emph{et al.} measured forward and reverse threshold pressures repeatedly on the same cell~\cite{guo2011}. For timing, one could allow recovery, reverse the pressure and route the cell to the next pore. The local pressure drop must remain steady during each passage and can differ from the reservoir pressure difference~\cite{preira2013}. Images could establish whether a detector records departure of the trailing edge or an earlier change of shape.

Recovery of shape alone does not guarantee reproducibility. Mak and Erickson found that cancer cells crossed subsequent constrictions faster even after prolonged relaxation~\cite{mak2013}. Repeating the reference passage at the original pressure and in the original direction after the series would test for drift. If the time drifts, a change between pores cannot be assigned to geometry alone. With one passage per cell, even size-matched groups require a model for variation in tension and viscosity across cells.

\section{Conclusions}

A transit time at high pressure determines the integrated resistance of the passage. For a long drop with a thin mobile film, comparing two lengths at one radius over the same pressures separates wall and opening resistance at leading order if the film thickness and opening coefficient stay fixed.

An accurate fit at two radii can conceal a large viscosity error. A time withheld from the fit in a longer pore can expose that error. The choice of pressure matters. In the speed-dependent film example, moving one long-pore passage to the pressure shared by all three pores revealed a discrepancy that was too small to detect at the lower pressure.

Even after separating the resistances, the times chiefly constrain the product of viscosity and the opening coefficient at the assumed precision. Reporting absolute viscosity requires calibrating that coefficient in the same pore with drops of similar size at a similar ratio of pressure drop to threshold. For cells, comparing passages also requires a reproducible mechanical state.

\section*{Author contributions}
M.~Wu: conceptualization, formal analysis, investigation, writing -- original draft, writing -- review and editing. Z.~Zhang: conceptualization, methodology, formal analysis, writing --
review and editing. J.~Olszewski: funding acquisition, validation, investigation, data curation, writing -- review and editing. Z.~Liu: formal analysis, investigation.
Z.~Peng: methodology, formal analysis, writing -- review and editing. R.~Ning: writing -- review and editing. Y.~Gao: formal analysis, writing --
review and editing. J.~Xu: conceptualization, methodology, supervision, writing -- original draft,
writing -- review and editing.

\section*{Conflicts of interest}
There are no conflicts to declare.

\section*{Data availability}
The authors will make the final version of the data and code publicly available through INDIGO after peer review (\url{https://doi.org/10.25417/uic.35496922}).

\section*{Acknowledgements}
J.~Olszewski gratefully acknowledges support from the Chancellor's Undergraduate Research Award (CURA),
University of Illinois Chicago.

This work used the Delta system at the National Center for Supercomputing Applications [award OAC 2005572] through allocation MCH260093 from the Advanced Cyberinfrastructure Coordination Ecosystem: Services \& Support (ACCESS) program, which is supported by National Science Foundation grants \#2138259, \#2138286, \#2138307, \#2137603, and \#2138296~\cite{boerner2023access}.

From June to December 2026, we used \mbox{GPT-5.5} to \mbox{GPT-6.3} in ChatGPT and Codex (OpenAI) and Opus 4 to 5.6 and Fable 5 to 5.2 in Claude Code (Anthropic) to help search and check the literature, write and test analysis and plotting code, run calculations and analyse data. The reported numerical results and figures come from our analysis and plotting scripts, with fixed random seeds for the simulated measurement errors. We take full responsibility for the accuracy and originality of this work.

\balance

{\small\setlength{\bibsep}{2.1pt plus 1pt minus 1pt}\interlinepenalty=10000
\providecommand*{\mcitethebibliography}{\thebibliography}
\csname @ifundefined\endcsname{endmcitethebibliography}
{\let\endmcitethebibliography\endthebibliography}{}

}
\clearpage
\newgeometry{twocolumn=false,left=24mm,right=24mm,top=24mm,bottom=24mm,headheight=15pt,headsep=12pt,footskip=28pt}
\onecolumn
\setcounter{page}{1}
\renewcommand{\thepage}{S\arabic{page}}
\setcounter{figure}{0}
\renewcommand{\thefigure}{S\arabic{figure}}
\renewcommand{\theHfigure}{SI.\arabic{figure}}
\renewcommand{\figurename}{Fig.}
\captionsetup[figure]{font={sf},labelfont=bf,labelsep=space,justification=raggedright,singlelinecheck=false,position=below,skip=6pt,hypcap=false}
\setcounter{table}{0}
\renewcommand{\thetable}{S\arabic{table}}
\renewcommand{\theHtable}{SI.\arabic{table}}
\pagestyle{fancy}
\fancyhf{}
\fancyhead[L]{\sffamily\fontsize{9.5}{11}\selectfont Supplementary Information}
\fancyhead[R]{\sffamily\fontsize{9.5}{11}\selectfont Constriction rheometry}
\fancyfoot[C]{\sffamily\fontsize{10}{12}\selectfont\thepage}
\renewcommand{\headrulewidth}{0.4pt}
\renewcommand{\footrulewidth}{0pt}
\raggedbottom
\providecommand{\suppLeading}{13.2}\linespread{1}\fontsize{10.5}{\suppLeading}\selectfont
\setlength{\parskip}{4pt plus 1pt minus 0.6pt}
\widowpenalty=10000\clubpenalty=10000
\setcounter{equation}{0}
\renewcommand{\theequation}{S\arabic{equation}}
\renewcommand{\theHequation}{SI.\arabic{equation}}
\setcounter{section}{0}
\renewcommand{\thesection}{S\arabic{section}}
\renewcommand{\theHsection}{SI.\arabic{section}}
\renewcommand{\thesubsection}{\thesection.\arabic{subsection}}
\renewcommand{\theHsubsection}{\theHsection.\arabic{subsection}}
\newcommand{\suppsection}[2]{\par\addvspace{12pt}\refstepcounter{section}\label{#2}\pdfbookmark[1]{\thesection\space #1}{supp.\arabic{section}}\noindent{\sffamily\bfseries\fontsize{14}{17}\selectfont\thesection\quad #1\par}\nobreak}
\newcommand{\suppsub}[1]{\par\addvspace{7pt}\refstepcounter{subsection}\pdfbookmark[2]{\thesubsection\space #1}{supp.\arabic{section}.\arabic{subsection}}\noindent{\sffamily\bfseries\fontsize{11.5}{14}\selectfont\thesubsection\quad #1\par}\nobreak}
\newcommand{\contentslineSI}[2]{\noindent\hyperref[#1]{\makebox[2.2em][l]{\textbf{\ref*{#1}}}#2\dotfill\pageref*{#1}}\par}
\setlength{\parindent}{0pt}
\setlength{\abovedisplayskip}{6pt}
\setlength{\belowdisplayskip}{6pt}
\emergencystretch=1em
\newcommand{\siMicron}{\textmu m}
\newcommand{\siSub}[1]{\par\addvspace{7pt}\noindent{\sffamily\bfseries\fontsize{11.5}{14}\selectfont #1\par}\nobreak}
\captionsetup[table]{font={sf},labelfont=bf,labelsep=space,justification=raggedright,singlelinecheck=false,position=above,skip=6pt,hypcap=false}
\newcommand{\siTab}{\fontsize{10.5}{13}\selectfont\renewcommand{\arraystretch}{1.08}\setlength{\tabcolsep}{3pt}}
\newcommand{\siMissing}{\textnormal{n/a}}
\newcommand{\siInt}{\textit{Intercept}}

{\raggedright\sffamily\bfseries\fontsize{14.6}{18}\selectfont
What single-cell mechanics can constriction rheometry read?\\
Identifiability theory and pore-geometry design\par}
{\raggedright\sffamily\fontsize{9.7}{12.5}\selectfont
\mbox{Mengren Wu}, \mbox{Zhifeng Zhang}, \mbox{Julian Olszewski}, \mbox{Zijian Liu}, \mbox{Zhangli Peng},
\mbox{Renjie Ning}, \mbox{Yuan Gao and Jie Xu}\par}

\medskip
{\sffamily\small
\contentslineSI{sup:threshold}{Passage threshold and pressure scales}
\contentslineSI{sup:loss}{Hydraulic assumptions at the openings}
\contentslineSI{sup:statistics}{Numerical tests of viscosity inference}
\contentslineSI{sup:stokes}{Resolved Stokes flow at the openings}
\contentslineSI{sup:free}{Timing a drop with a freely deforming interface}
}
\smallskip
Figures, equations, sections and tables without the prefix S refer to the article. Citation numbers follow its reference list.

\suppsection{Passage threshold and pressure scales}{sup:threshold}

\suppsub{Maximum capillary load}

Scale the height and inverse radius of each spherical cap by the core radius. Define the dimensionless height $Y$, volume $v$ and inverse radius $F$ by
\[
 Y=\frac{y}{b},\qquad v=\frac{Y(3+Y^2)}{6},\qquad
 F(v)=\frac{2Y}{1+Y^2}.
\]
In stage I, the dimensionless leading volume is $\xi/b$ and the total dimensionless volume is $d=D/b$. Hence
\begin{align}
 b\Delta\kappa&=F(v)-F(d-v),\nonumber\\
 F'(v)&=\frac{4(1-Y^2)}{(1+Y^2)^3},\quad
 F''(v)=\frac{32Y(Y^2-2)}{(1+Y^2)^5}.
\end{align}
Before the front becomes hemispherical its scaled height is less than one, while the rear height exceeds $\sqrt{2}$. The difference in inverse radii is strictly concave. Its derivative changes from positive to negative during cap formation. The difference decreases through stages II and III. By reflection, the only other candidate for the global maximum is the terminal disk. We compare both values. In Fig.~2h the peak exceeds the load at the hemisphere by only 2.77 parts per million.

We applied Gaussian quadrature separately to each stage, splitting the integral at the formation peak and using cap height in stage III. We checked the 32-point rule on each interval against adaptive integration along the path with independent radial integration of viscous losses. The maximum relative time difference was below $1.5\times10^{-10}$ in 169 passing cases. We also tested 99 cases at or below threshold. Across 335 positions the maximum discrepancy between circular-slice and aperture-flux calculations was below $1.1\times10^{-13}$ of the reference throughput.

\suppsub{Pressure and speed scales}

At equal cap volumes the two curvatures coincide. The core speed at this midpoint of stage III is $W=c\Delta P/(A_c\mathcal R_{\rm III})$. We use the carrier density $\rho_0=1000$~kg\,m$^{-3}$ and define
\[
 {\rm Ca}_0=\frac{\eta_0 W}{\sigma},\qquad
 {\rm Ca}_d=\frac{\eta_d W}{\sigma},\qquad
 {\rm Re}_0=\frac{2\rho_0 rW}{\eta_0}.
\]
In the reference pore at 3600~Pa the 15~\siMicron{} drop gives midpoint values of 0.0306, 6.12 and 0.159, respectively. At a fixed film fraction the midpoint drop capillary number is proportional to $\Delta P/P_c$. For a 1\% film these factors are 0.214, 0.218 and 0.175 in the reference, narrow and long pores at a viscosity ratio of 200. At a ratio of ten they fall to 0.093, 0.069 and 0.057. The factors are independent of tension because $P_c$ scales with tension.

The volume transfer speed at a pinned rim need not match the speed of a translating meniscus. To put the film thicknesses in context, we inserted the midpoint speed into Bretherton's law for a long bubble, $h/r=0.643(3\mathrm{Ca}_0)^{2/3}$.\textsuperscript{28} With a 1\% film in the speed calculation, this gives 1.6\% at 150~Pa and 13.1\% at 3600~Pa in the reference pore. At 400 and 3600~Pa the corresponding fractions are 1.5\% and 6.7\% in the narrow pore and 2.6\% and 11.4\% in the long pore. At low capillary number and large viscosity ratio the steady long-drop film approaches $2^{2/3}$ times the bubble thickness.\textsuperscript{30} The speed law in Table~3 sets 1\% at 520~Pa in the reference pore, where Bretherton's law gives 3.6\%. A short pore need not establish a steady film.

\siSub{Sensitivity to the last stages of passage}
The inlet model predicts its largest speed during retraction of the last cap. For the reference drop with a 1\% film the minimum resistance coincides with the most negative capillary load in stage V. At zero cylindrical length only the carrier terms remain, so
\[
 W_{\max}=\frac{c(\Delta P+P_c)}{A_c\mathcal R_{\rm V}},\qquad
 \mathcal R_{\rm V}=c^2\left[\frac{8\eta_0L}{\pi r^4}+\frac{3\eta_0}{r^3}\right].
\]
In the reference pore the peak carrier Reynolds number reaches 2.58 at 900~Pa and 9.38 at 3600~Pa. The creeping-flow approximation is therefore questionable during this brief interval. At 3600~Pa stage V accounts for 0.036\% of the predicted time and stages IV and V together account for 0.62\%. Retaining one drop opening through both late stages increases the total time by 5.1\% at 3600~Pa and by 2.2\% at 150~Pa. This change tests the effect of the end resistance and does not bound the error from inertia.

\siSub{What the outlet force balance constrains}
During stages III to V the outlet transmits $J=A_c W$. Consider the drop liquid downstream of the outlet plane. Its surface comprises the circular cut and an interface of area $S$. Let $\beta$ be the mean upstream axial projection of the outward unit co-normal to the rim on this interface. Let $F_0$ be the upstream component of the net carrier traction on the interface, with the downstream pressure as the pressure datum. For a circular rim of fixed radius $b$, uniform tension and no wall contact, axial balance without inertia gives
\[
 A_c\langle p-2\eta_d\partial_z u_z\rangle=2\pi b\sigma\beta+F_0,\qquad
 |\beta|\leq 1 .
\]
This relation constrains a force. To calculate power we need the velocity at which each traction acts. With a fixed rim the dissipation rate in the downstream drop liquid satisfies
\[
 \Phi_d=2\pi b\sigma\beta W-\sigma\frac{dS}{dt}
  +\int_{\rm cut}\mathbf t_d\cdot(\mathbf u-W\mathbf e_z)\,dA
  +\int_{\rm interface}\mathbf t_0\cdot(\mathbf u-W\mathbf e_z)\,dA .
\]
Here $\mathbf t_d$ is the traction on the cut and $\mathbf t_0$ the carrier traction. The first integral vanishes for uniform axial plug flow across the cut. The second depends on the motion of the interface relative to that plug. The axial force alone fixes neither integral. A moving rim would introduce a further boundary term. For a spherical cap on a fixed rim, $\beta=F(v)$ and the first two terms cancel exactly.

Two estimates illustrate the scale of the tension terms. Setting $\beta=1$ over the transfer of volume $V_d$ through a cut of area $A_c$ gives $2\sigma V_d/b$ for the maximum rim force multiplied by the throughflow displacement. Subtracting the surface energy of a sphere of radius $R_d$ gives work per unit volume $\sigma(2/b-3/R_d)$, or 94.25~Pa for the reference drop. This estimate treats the entire downstream surface as new. The prescribed path starts stage III with a hemisphere already outside. From then to the final disk the swept volume is $A_c(D-H)$ and the increase in cap area is $\pi b^2[Y(d)^2-1]$. The corresponding estimate per unit total drop volume is
\[
 \frac{2\sigma}{b}\left(1-\frac{H}{D}\right)
 -\frac{\sigma}{bd}\left[Y(d)^2-1\right]=99.07~{\rm Pa}.
\]

For comparison, let $J_2$ denote the flux calculated with two equal drop openings during full occupancy and unit coefficients. The outlet drop term acts from the start of stage III to the end of stage V. Its work per unit drop volume is
\[
 \frac{1}{D}\int_{L+H}^{D+L}\frac{3\eta_d J_2}{2b^3}\,d\xi
 =0.46305\,\Delta P+6.748~{\rm Pa}
\]
for the reference drop and pore. This expression is linear in pressure because the prescribed resistance and curvature do not depend on pressure. It equals the two tension estimates at 189 and 199~Pa, respectively, compared with $P_c=126$~Pa. At 520 and 3600~Pa it reaches 248 and 1674~Pa. The estimates omit the two traction integrals. They give pressure scales without establishing a transition pressure or zero outlet dissipation. We retain equal openings as a sensitivity test, including at low speeds near threshold.

At 150~Pa, or 1.19 times the threshold, the reference transit time is 373~ms with the inlet loss and 604~ms with equal openings. Both calculations use a 52~nm film and unit coefficients. Their high-pressure coefficients are 39.0 and 69.1~Pa\,s, respectively. These are predictions under two assumptions. The force balance does not require a measured time to fall between them.

\suppsub{Pore length and end losses}

In our earlier phase-field simulations the drop and pore radii were 2.6 and 0.5~\textmu m, respectively. The drop viscosity was 12~mPa\,s and the carrier viscosity was 1.2~mPa\,s. The pressure drop was 100~Pa and the tension was 0.01~mN/m. We compared the published times with three assignments of the opening losses at unit coefficient (Table~\ref{tab:lengths}).

\par\medskip\noindent\begin{minipage}{\linewidth}
\captionof{table}{Transit times in seconds. The phase-field times are approximate readings from Fig.~4(b) of Tang \emph{et al.}\textsuperscript{21} The sealed limit uses the inlet model without a film. The last four columns assume a film of 10\% of the pore radius. Stokes denotes the prescribed shapes with independent leakage in Section~\ref{sup:stokes}.}
\label{tab:lengths}
\centering\small
\setlength{\tabcolsep}{3pt}
\begin{tabular*}{\columnwidth}{@{\extracolsep{\fill}}lrrrrrr@{}}
\toprule
Length (\textmu m) & Phase field & Sealed & Inlet & Throughout & Equal & Stokes\\
\midrule
1 & 0.22 & 0.479 & 0.243 & 0.244 & 0.364 & 0.514\\
2 & 0.34 & 0.842 & 0.342 & 0.343 & 0.462 & 0.695\\
4 & 0.55 & 1.574 & 0.542 & 0.546 & 0.663 & 0.998\\
\bottomrule
\end{tabular*}
\end{minipage}\par\medskip

The inlet model counts a drop term until the rear enters and a carrier term at the outlet throughout. The column labelled Throughout keeps one term for each liquid even after the rear enters. Equal assigns a drop term to the outlet in place of the carrier term from stage III onwards. These variants share the five-stage geometry and film mobility of this article.

The inlet model gives 1.10, 1.00 and 0.99 times the phase-field values in order of increasing length. Retaining a drop term after the rear enters changes these predictions by less than 0.7\%. The graph cannot distinguish these two assignments. A straight line fitted to the phase-field times has an intercept of 0.115~s. The inlet and equal-opening models give 0.142 and 0.264~s despite nearly identical slopes of 0.100~s/\textmu m. The assumed film thickness limits the comparison.

\suppsection{Hydraulic assumptions at the openings}{sup:loss}

\suppsub{Contribution to the high-pressure coefficient}

In the volume coordinate the drop and carrier opening terms act over total distances of $D-H$ and $D+2L+H$, respectively. The share of $M$ due to the drop opening is
\[
 \frac{3\chi\eta_d A_c(D-H)}{2b^3 c M}.
\]
With $\chi=1$ and a common film fraction of 1\%, this share is 77\% in the reference pore, 61\% in the narrow pore and 63\% in the long pore. At a common fraction of 5\% the shares rise to 93\%, 87\% and 88\%. At 10\% they reach 96\%, 93\% and 93\%.

Narrowing the pore has a different effect under the two film assumptions. For films occupying 2\%, 5\% and 10\% of the reference radius, narrowing raises $Z$ by 17.8\%, 8.9\% and 5.2\% at equal fractions and by 7.5\%, 15.1\% and 31.0\% at equal thicknesses. Doubling the length raises $Z$ by 13.4\%, 6.2\% and 3.4\%, respectively.

At fixed radius and thickness the integrated drop opening term is independent of length. Only the carrier opening term contributes to the change in opening losses. It accounts for 0.16\% of the increase in $Z$ on doubling the length at a film fraction of 1\% and 1.0\% at a fraction of 10\%. With one drop opening throughout, the opening terms would account for 14\% and 53\% of these increases in that model. For Fig.~3c the ratio of the integrated core term to the drop opening term is
\[
 \frac{cL(D-2H)/K_d}{3\chi\eta_d(D-H)/(2b^3)} .
\]
This ratio is 0.286 at the reference properties and falls to 0.034 at a film fraction of 10\%. The contours compare two contributions at fixed geometry as the film fraction and viscosity ratio vary. In panel (d) the film fraction stays at 1\% during the length change.

\suppsub{Sensitivity to the form of the resistance}

We first asked whether the large error in viscosity in Fig.~5a depends on the resistance law. Each law generated four noiseless means with a film fraction of 1\% in both pores. We then fitted the same law with a common thickness and predicted the times at 400~Pa in two other pores.

We removed the internal shear term $\pi b^4/(8\eta_d)$ from the mobility in eqn~(6) and recalculated the flow ratio. This algebraic test supplies no new interfacial stress condition for a cell membrane. The fitted thickness reached the upper bound in both searches. The standard search gave a viscosity 29\% too high and a maximum time error of 9.5\%. Widening the range reduced these errors to 8.3\% and 2.1\%. The large viscosity underestimate in Fig.~5a thus depends on internal shear in this calculation.

\siSub{Changing the outlet term}
We restored internal shear and tested four opening assignments. In the inlet model the error in viscosity was $-44.8$\%. Assigning a drop term to one end throughout the transit gave $-42.1$\%. Assigning equal losses to the two drop ends during full occupancy gave $-28.0$\%. In a fourth calculation we limited the outlet loss using a capillary pressure scale. The viscosity error was then $-46.2$\%. In that order, the largest absolute errors in the four fitted times were 0.60, 0.34, 0.13 and 0.90\%. The long-pore prediction errors were $+27.8$, $+25.8$, $+22.7$ and $+22.4$\%. At the intermediate radius the errors were $+2.0$, $+2.7$, $+1.7$ and $-15.9$\%.

For the fourth calculation let $\mathcal R_b$ include all resistance except the outlet term. During stages III to V define
\[
 A_d=\frac{3\eta_d}{2b^3},\quad A_0=\frac{3c^2\eta_0}{2r^3},\quad
 p_*=\frac{2\sigma}{b}(1-b\kappa_{\rm front}),\quad
 J_2=\frac{c\Delta P-2\sigma\Delta\kappa}{\mathcal R_b+A_d}.
\]
We used $J=J_2$ if $A_dJ_2\le p_*$. Otherwise we used
\[
 J=\frac{c\Delta P-2\sigma\Delta\kappa-p_*}{\mathcal R_b+A_0}.
\]
This prescription tests a possible pressure dependence. Section~S1.2 gives no rigorous bound on power. The additional pressure cost stays finite as $\Delta P$ increases, so this prescription gives the same high-pressure coefficient $M$ as the inlet model. Its excess transit time in the reference pore fell from 2.6\% at 3600~Pa to 0.3\% at 36~kPa.

\siSub{Changing the model between generation and fitting}

We then changed the opening assignment between generation and fitting. Consider the intercept $2Z_1-Z_3$ for the reference and long pores. Changing from the inlet model to equal openings doubles the integrated drop contribution while reducing the carrier contribution. At a film fraction of 1\% the full intercept changes from 0.301 to 0.600~Pa\,s. This difference can strongly bias the fitted viscosity.

We generated times with equal openings and fitted the inlet model to two radii, two lengths or all three pores. The input films occupied 1\% of each radius. The two-pore fits used a common fraction. The three-pore fit used one fraction per radius and both long-pore pressures in Table~3. With $\chi=1$, the fitted viscosity exceeded the input by 98, 102 and 99\%, respectively. With the input viscosity supplied, the fitted coefficients were 1.98, 2.02 and 2.00. The largest absolute timing error over these six fits was below 1.56\%.

We next generated the times with the pressure scale $p_*$ and fitted the inlet model with $\chi=1$ and one thickness per radius. Using both long-pore settings gave a viscosity error of $+4.3$\%, a maximum absolute time error of 15.8\% and a score of 16.0. Using only the high pressure in the long pore gave $+9.3$\%, 3.6\% and 1.67, respectively. We compared each score with the corresponding fixed-film cutoff in Section~S3.6.

\suppsub{Errors specific to one pore}

We changed one property in the generating model and fitted the five noiseless means with one film thickness per radius and unit inlet coefficients. Raising the inlet coefficient in the narrow pore by 10\% increased the fitted ratio of wide to narrow film thickness by 20\% for equal fractions and 43\% for equal thicknesses. The same perturbation in the long pore reduced both viscosity estimates by 9.9\%. A 20\% reduction in long-pore film thickness alone gave an 11.1\% viscosity underestimate. A 20\% increase gave a 7.0\% overestimate. The largest time error in these tests was below 0.16\% and all scores were below 0.0065.

We screened 16\,384 candidate points and refined from the best in each of 16 rectangles in the two log film fractions and from the nominal properties. The wider search also included the optimum from the standard search. We checked the scores with 128 quadrature nodes per interval and refitted with the pressure gain as an explicit variable. No selected solution reached a bound.

We also generated times with a long-pore radius 2\% below or above the nominal 5.2~\siMicron. We held the film in both wide pores at 52~nm and used either 24 or 52~nm in the narrow pore. Fitting the nominal geometry gave a viscosity 10.3\% too low for the smaller radius and 8.5\% too high for the larger radius. All scores were below 0.0085 and all time errors below 0.19\%. Neither set of film bounds was reached.

For the designs in Table~1 with equal film fractions, a 1\% prior standard deviation on each radius, length and local pressure drop raises the local standard deviation of log viscosity from 0.051 to 0.108 with the narrower second pore and from 0.057 to 0.118 with the longer one. A 2\% prior gives 0.175 and 0.210.

\suppsub{Flow at the onset of passage}

Extending the ratio of total flow to drop throughput to the pinned cap sets the pressure multiplier in eqn~(11). We illustrate the effect of releasing this constraint at the instant when the core has zero cylindrical length. Let $\mathcal R_{\rm out}$ denote the resistance to carrier flow through the pore and its opening, and let $\mathcal R_{\rm drop}$ denote the drop access resistance. As in eqn~(8) these are
\[
 \mathcal R_{\rm out}=\frac{8\eta_0 L}{\pi r^4}+\frac{3\eta_0}{2r^3},
 \qquad \mathcal R_{\rm drop}=\frac{3\eta_d}{2b^3}.
\]
Suppose flow past the cap has a positive resistance $B$ and carries the difference between total flow and drop throughput. We minimise half the dissipation minus the net driving power,
\[
 \frac{\mathcal R_{\rm out} Q^2+\mathcal R_{\rm drop} J^2+B(Q-J)^2}{2}
 -\Delta P\,Q+2\sigma\Delta\kappa\,J ,
\]
with respect to the two fluxes. At stall the drop throughput vanishes, so
\[
 Q=\frac{\Delta P}{\mathcal R_{\rm out}+B},\qquad
 \frac{B}{\mathcal R_{\rm out}+B}\Delta P=2\sigma\Delta\kappa .
\]
Here carrier liquid can still pass the cap. The factor multiplying the pressure is smaller than unity, whereas the constrained model uses the flow ratio $c$ which exceeds unity for a finite film. This difference matters near the threshold. For example, take $B=5\mathcal R_{\rm out}$ at the formation peak. The local pressure required for the reference drop is then 1.2 times the static value of 127.19~Pa, or 152.63~Pa. This example allows a wider path for leakage than the narrow gap around the pinned cap in Section~\ref{sup:stokes}. All timed comparisons use the constrained path. For the reference drop and pore the static threshold exceeds the constrained one by the factor $c$, which is 1.009, 1.019, 1.053 and 1.116 at film fractions of 1\%, 2\%, 5\% and 10\%.

\suppsub{Corrections to the resistance differences}

At fixed film fraction, replacing the carrier term at the outlet by a drop term from the start of stage III adds $(E_d-E_0)(1-H/D)$ to $Z$. Retaining one drop opening throughout instead of ending it at the inlet adds $(E_d-E_0)(L+H)/D$ to the inlet model. All three assignments have the same quadratic contribution from carrier flow through the pore. A two-point intercept removes a linear term but retains a contribution from this curvature.

Even for a very long drop, a small correction to the opening term can compete with the difference in wall losses. For a thin mobile film, the inlet term expands as
\[
 E_d=m_e[1+2f+O(f^2+\lambda^{-1})],\qquad
 m_e=\tfrac32\chi\eta_d .
\]
For a fixed radius ratio and comparable thicknesses, a difference of order $m_e f$ is small relative to the leading wall term if
\[
 \chi\lambda f^2 r/L \ll 1 .
\]
Finite length and internal shear also affect the differences in Section~S3.5. For eqn~(19), define the remainders relative to wall terms $m_w$ and $2m_w/q$. The inferred relative viscosity error then contains the additional term $(2\epsilon_1-\epsilon_3)/m_e$.

For Fig.~\ref{sup:crossFig}a,b we evaluated the full coefficients at the reference drop radius on 241 logarithmically spaced viscosity ratios from 100 to $10^5$ and 97 reference thicknesses from 8 to 104~nm. Both laws give identical coefficients in pores 1 and 3. We located the crossing by matching the coefficients in pore 2. At a reference thickness of 52~nm the common narrow-pore coefficient is 4.9226~Pa\,s and the length difference $Z_3-Z_1$ is 0.0965~Pa\,s. We checked the narrow-pore times by direct and reflected integration. In the long-drop example with equal thicknesses at a viscosity ratio of 3100, the difference in opening terms is 0.1129~Pa\,s, compared with a reference wall term of 0.0996~Pa\,s from the full mobility.

\suppsection{Numerical tests of viscosity inference}{sup:statistics}

\suppsub{Two drops of equal size}

We distinguish a close match with two different viscosities from a second numerical solution of all three timing equations. We used a drop radius of 15~\textmu m, a pore radius of 5.2~\textmu m, a length of 8~\textmu m and pressure drops of 150, 520 and 900~Pa.

For the pair in Fig.~1 we lowered the viscosity from 0.200 to 0.150~Pa\,s and matched the times at 150 and 900~Pa by adjusting the tension and film fraction. The second drop has tension 0.50822602072~mN/m and film fraction 0.00412433877745. Its time at 520~Pa is 0.098\% shorter. Direct integration agreed with the solver within a relative difference of $10^{-14}$. The unweighted singular values of the derivatives of log times with respect to log tension, log viscosity and log film fraction were
\[
 \begin{aligned}
 &(1.896,\ 0.938,\ 5.57\times10^{-4}),\\
 &(1.901,\ 0.911,\ 8.34\times10^{-4}).
 \end{aligned}
\]
Both drops thus have one weakly constrained combination of properties. We tested five other pressures in this pore, 200, 250, 300, 1800 and 3600~Pa.

We then took the first drop as the target and allowed all three properties to vary. Starting at 0.491~mN/m, 0.221~Pa\,s and a film fraction of 0.06, we found a solution at 0.49081210965~mN/m, 0.22054896441~Pa\,s and 0.06025497552. This fraction exceeds the standard upper bound of 0.05. With unrounded parameters the maximum relative difference between the two sets of three times was below $10^{-13}$ with both 144 and 288 quadrature nodes. The two logarithmic Jacobians have determinants of $-9.90\times10^{-4}$ and $1.39\times10^{-3}$. Each solution is locally isolated. At 200~Pa the times differ by 0.195\%. Keeping each film fixed and doubling the length at 520~Pa gives 94.78 and 81.53~ms.

For the pair in Fig.~1 the critical pressures with the prescribed flow ratio are 126.052 and 127.734~Pa. Between them only the first drop passes. At 1.01, 1.05 and 1.10 times the higher threshold, the second drop takes 42.0\%, 5.50\% and 1.26\% longer, respectively. The separation of 1.68~Pa exceeds the nominal calibration uncertainty of about 0.38~Pa at this pressure. A common gain error shifts both thresholds together. Resolving the difference in practice also requires stable local pressures and a model for leakage near stall.

\suppsub{Paired simulations and fit limits}

For the shared fraction and the separate films, each generating fraction was 0.01. For the shared thickness we used 52~nm throughout. In that fit the film coordinate is the fraction in the reference pore. For two lengths at the same radius this gives the same model as a shared fraction.

We used 256 vectors of 31 independent standard normal draws from PCG64 with seed 8940351. The first 16 draws supplied the timing errors in the second pore and the next 13 those in the reference pore, in order of increasing pressure. The last two supplied the radius and pressure calibration errors. We used each vector across designs and film assumptions.

We allowed radii from 8 to 40~\textmu m in both designs. We varied the log ratio of viscosity to 0.2~Pa\,s from $-1.5$ to 1.5. The log pressure gain was bounded in magnitude by 0.018. For each set of other parameters we expressed tension as a fraction of the maximum compatible with passage at every setting. Its log fraction lay between $-6$ and $-10^{-6}$. For the two ranges in Table~2 we used the same draws.

We screened 8192 Sobol points and refined the fit from three initial guesses for a shared film and four for separate films. The wider search also started from the selected fit in the standard range. The solver used 24 quadrature nodes per interval. Recomputing the selected scores with 64 nodes changed them by less than $1.1\times10^{-10}$. Some starting points failed to converge, but all selected solutions converged. A finite search can miss additional minima.

We used the delta method to estimate the Monte Carlo standard error of the paired difference in root mean squared errors. Subtracting the error with the longer pore from that with the narrower pore gave $-0.0063$ for a common fraction and $+0.0430$ for a common thickness. The corresponding standard errors were 0.0008 and 0.0044. With the upper pressure reduced to 900~Pa the differences were $-0.0064$ and $+0.0424$.

\begin{figure}[!htb]
\centering
\includegraphics[width=.93\linewidth]{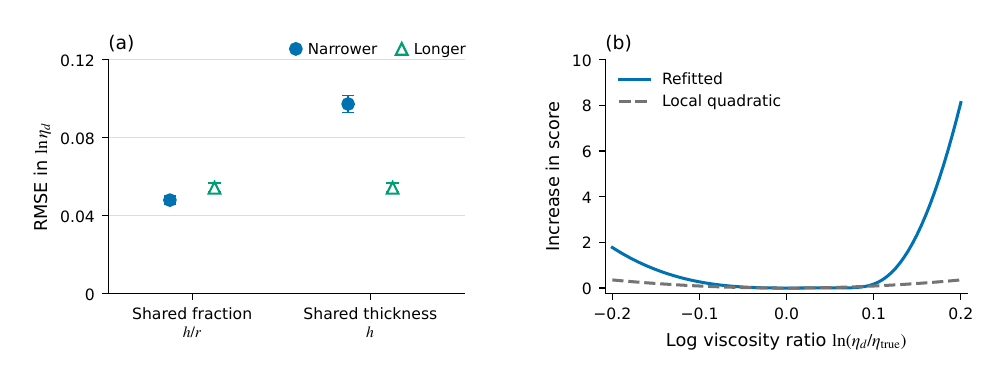}
\captionof{figure}{Viscosity estimates at matched pressure drops and repeat counts. (a) Root mean squared log error for the two choices of second pore. Bars give one Monte Carlo standard error over 256 paired simulations. Each fit uses the generating film law. (b) Score after refitting the other parameters to the noiseless means for two radii with a shared thickness. The dashed curve uses the local curvature at the true viscosity.}\label{sup:pairedFig}
\end{figure}

A fitted parameter within $10^{-6}$ of a limit in the optimisation coordinates counted as reaching that limit. With a shared film, widening the range left the errors in Fig.~\ref{sup:pairedFig}a unchanged to three decimal places. With separate films, the root mean squared error rose from 0.488 to 0.579 for the radius pair and from 0.513 to 0.620 for the length pair.

For the profile in Fig.~\ref{sup:pairedFig}b we fixed the log viscosity ratio at 81 values between $-0.2$ and 0.2. At each value we optimised the remaining parameters from nine starting fractions. We compare the resulting increase in score with the square of the log ratio divided by the local variance. No selected fit reached a film bound.

\suppsub{Fitting an incorrect relation between films}\label{sup:speed}

In Fig.~5a we fitted noiseless mean log times, the input radius and a zero log gain using the weights of eqn~(12). We screened 16\,384 Sobol points and refined from the best candidate in each of eight intervals of log film fraction. We also started from the input drop properties at the nominal film. We checked all 240 fitted times in the two search ranges by adaptive integration. The largest relative difference from Gaussian quadrature was below $3\times10^{-14}$.

Reversing the mismatch gave a smaller error. With an input thickness of 52~nm, the fitted common fraction reached the upper bound of 5\% and the viscosity estimate exceeded the input by 11.0\%. The wider search gave a fitted fraction of 5.9\% and an overestimate of 10.4\%.

For the continuous curve in Fig.~5b we held the short-pore thickness at 52~nm. At each of 81 ratios we calculated the two times and solved for a common thickness and a viscosity at fixed size, tension and pressure. The recovered thickness and viscosity varied continuously through the equal-thickness case on this grid. For a separate check, we matched the first time at each of 241 trial film fractions. Along this sequence the second time decreased monotonically. We found no competing crossing in the sampled range. The symbols use the four settings and joint fit described above.

\siSub{How much viscosity error can a good fit conceal?}
We used the pressures, repeat counts and two radii in Table~1. For each viscosity ratio (200, 1000, 5000, 20\,000 and $10^5$), we chose the common film fraction to give a prescribed percentage increase
\[
 X_L=100\big[M(2L)/M(L)-1\big]
\]
in the wider pore. Of 12 target increases from 0.3 to 30\%, we retained each that could be attained with a reference thickness between 5 and 520~nm. This gave 32 combinations. We fitted one thickness to the four noiseless times, allowing the fraction in the wider pore to range from $1/600$ of the generating fraction to 0.30. We varied the log viscosity within 2.5 of its generating value. We retained distinct local minima with $S<3.5$ to find large errors compatible with a small residual. This score is a screening criterion for the comparison.

\begin{figure}[!htb]
\centering
\includegraphics[width=.66\linewidth]{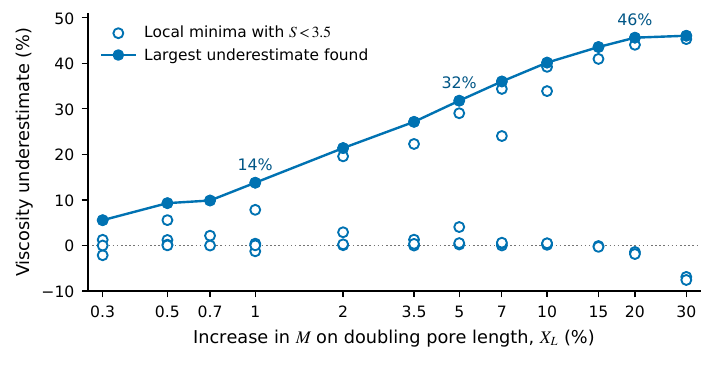}
\captionof{figure}{Viscosity errors hidden by a fit at two radii. The abscissa gives the percentage increase in the high-pressure coefficient on doubling the length of the wider pore. Symbols show local minima of the common-thickness fit with $S<3.5$ for times generated with equal film fractions. The line joins the largest underestimates found at each sampled increase.}\label{sup:envelopeFig}
\end{figure}

\begin{figure}[!htb]
\centering
\includegraphics[width=.93\linewidth]{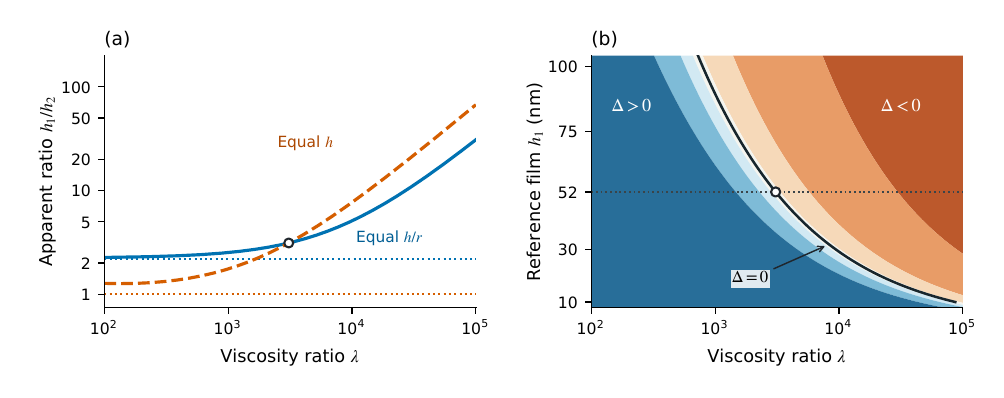}
\captionof{figure}{Loss of contrast between film laws in three pores. (a) Apparent thickness ratio from eqn~(21) for a reference film of 52~nm, on a logarithmic scale. Dotted lines mark the true ratios. (b) Difference $\Delta$ between the apparent ratios for equal fractions and equal thicknesses, in that order. Darker shades indicate larger magnitudes. The black curve marks equality. The circle in (a,b) marks the same crossing.}\label{sup:crossFig}
\end{figure}

The search found 56 such minima (Fig.~\ref{sup:envelopeFig}). For $X_L$ of 1, 5 and 20\%, the largest underestimates required fitted films of about 1.0, 1.4 and 2.3~nm, respectively. At 1\% the largest error came from a secondary minimum. For that same input the best fit missed viscosity by less than 0.05\%. Repeating the search with a 5~nm lower limit on fitted thickness reduced the three maxima to 8, 29 and 44\%. These extrema depend on the allowed thicknesses and the sampled cases.

\siSub{A film that depends on speed}
For the speed test we solved the following equation for one film fraction at each setting,
\[
 f=0.01\left(\frac{W_{\rm mid}(f)}{W_0}\right)^{2/3},
\]
where the midpoint speed is
\[
 W_{\rm mid}=\frac{c\Delta P}{A_c\mathcal R_{\rm III}}
 =\frac{c\Delta P}{A_c(a_0+a_1L)}.
\]
The reference speed $W_0=2.2101$~mm/s is the midpoint speed at 520~Pa in the reference pore with a film fraction of 0.01. The prescribed film remains constant along the path at that setting, so this calculation excludes liquid storage in an evolving film.

Fitting a common thickness to the four settings generated this way gave scores of 0.16 for two radii and 162 for two lengths. The corresponding viscosity errors were $-44\%$ and $-30\%$. The smaller score therefore concealed the larger error. The chosen speed dependence illustrates one possible departure from a fixed film.

To match the midpoint speed at 520~Pa in the reference pore, we used the input drop properties and film fraction to calculate the pressure drop in the long pore. At this pressure drop of 637~Pa, the film equation gave the same thickness of 52~nm in both pores. The two times were 76.87 and 76.72~ms. With size and tension known, we fitted viscosity and a common thickness to these two times alone. Scanning the thicknesses along the curve of constant reference time gave a single crossing in the wider search range. This numerical check does not establish global uniqueness.

For the local uncertainty calculation with a speed-dependent film, we replaced the prefactor 0.01 by an unknown common scale and differentiated through the implicit equation. For a pressure-independent shared fraction of 10\%, the local standard deviations of log viscosity for two radii and two lengths were 0.069 and 0.134. These derivatives extend outside the standard fitting range.

\suppsub{Predicting an extra passage}

For Fig.~5c,d we retained the fitted pressure gain and all fitted drop and film parameters. With equal fractions as input, the common-thickness fit overpredicted the long-pore time at 400~Pa by 27.8\%. Reversing the laws gave a 13.8\% underestimate. Widening the film bounds changed either error by less than 0.2 percentage point.

We also fitted both shared laws to noisy data. Each had one film parameter. With the long pore added, the generating law gave the lower score in 254 of 256 trials for equal fractions and 252 for equal thicknesses. The corresponding counts for an intermediate radius were 158 and 211. The median score differences in favour of the generating law with the long pore were 22.6 and 8.2. These comparisons rank two prespecified hypotheses.

For equal fractions and only two radii, the generating law gave the lower score in 145 trials and the median score difference in its favour was 0.08. Widening the bounds reduced the number of correct selections to 96. In 60 trials the competing fit found a lower score with a reference film fraction above 5\%. This changed the preferred law in 49 cases. With the long pore included, the wider bounds gave 243 and 250 correct selections for equal fractions and equal thicknesses, respectively.

\suppsub{A separate thickness for each radius}

To assess the leading approximation in eqn~(21), we used the full high-pressure coefficients in its right-hand side. We obtained 1.28 for a true ratio of one and 2.30 for a true ratio of 2.17. All fits in Fig.~6 use the finite-pressure time integral.

We reused the paired errors from the two-pore comparison. PCG64 with seed 98721 supplied one additional independent timing error per trial at 400~Pa. For the intermediate radius we estimated three film fractions. For the long pore we estimated two, with the same fraction at both lengths. Each fraction had the bounds in Table~2. We fitted tension, viscosity, size and pressure gain jointly with these fractions. In the subset of two lengths both generating laws give the same observations.

We screened 8192 Sobol points and refined from five to ten starts per trial, including high film fractions to search for a second minimum. The wide search included the solution from the standard range. Some initial guesses failed to converge, but all selected fits converged. Recomputing the scores with 64 nodes changed them by less than $10^{-10}$. We repeated all 1024 fits that included the long pore, using a separate pressure gain coordinate, different initial values and 40 nodes per interval. On checking the repeats with 96 nodes, the largest absolute difference from the original scores was below $1.7\times10^{-11}$.

For equal fractions, placing the extra passage in the long pore instead of the reference pore reduced the root mean squared log viscosity error by 0.389 with a paired Monte Carlo standard error of 0.019. For equal thicknesses the reduction was 0.397 with standard error 0.019. In the long-pore design the local standard deviation was 0.092 under either law. After dropping the narrow-pore timings it was 0.093.

We then generated times with a common film fraction of 2\%, 5\% or 10\% and again fitted one fraction per radius. The local standard deviations of log viscosity were 0.066, 0.063 and 0.183 with all three pores and 0.067, 0.063 and 0.346 with the two lengths alone. Equal thicknesses of 2\%, 5\% and 10\% of the reference radius gave 0.066, 0.059 and 0.170 with all three pores.

With two radii at one length, the standard film bounds were active in 190 of 256 fits for equal fractions and 201 for equal thicknesses. With the long pore added, no fit reached a bound for equal fractions and 27 did for equal thicknesses. Widening the film range left the 2.5th percentile of the fitted thickness ratio at 1.59 for equal fractions but reduced it from 0.62 to 0.25 for equal thicknesses.

At the reference drop properties, the time has a minimum as a function of film fraction. In the reference pore the minimum occurred at 3.20\% at 150~Pa and 3.61\% at 3600~Pa. In the long pore it occurred at 5.06\% at 400~Pa. In the narrow pore the minima at 400 and 3600~Pa were at 5.46\% and 5.36\%, both just beyond the standard upper bound.

To isolate the role of the inlet loss, we replaced $b^{-3}$ by $r^{-3}$ only in the drop term at the inlet in eqn~(8). The narrow-pore time then decreased at every step of a 3901-point scan from 0.5\% to 20\% at both pressures. The thicker branch thus depends on assigning the inlet loss to the shrinking core. With this change in both generation and fitting, the three-pore local standard deviations for equal fractions were 0.103, 0.095, 0.116 and 0.176 at 1\%, 2\%, 5\% and 10\%.

\siSub{When the difference of two resistances loses information}
Let $\rho_h=h_1/h_2$ and write the exact high-pressure coefficients as
\[
 \begin{aligned}
 Z_1&=m_e+m_w+\epsilon_1,\\
 Z_2&=m_e+\rho_h m_w+\epsilon_2,\\
 Z_3&=m_e+2m_w+\epsilon_3 .
 \end{aligned}
\]
The remainders include finite-length corrections, internal shear in the core and the film dependence of the opening loss. Substitution into the rightmost expression of eqn~(21) gives the error in the apparent ratio,
\[
 \widehat{\rho}_h-\rho_h=
 \frac{\delta_{21}-(\rho_h-1)\delta_{31}}{m_w+\delta_{31}},
 \qquad \delta_{i1}=\epsilon_i-\epsilon_1 .
\]
For ratios of order unity, a sufficient condition is that both remainder differences be small relative to the wall term. Small errors relative to the total resistance need not meet this condition. In addition, we would withhold the ratio if the uncertainty interval for the measured length difference in resistance included zero.

At a reference thickness of 52~nm, the apparent ratios for two distinct film laws cross near a viscosity ratio of 3081 (Fig.~\ref{sup:crossFig}a). In the narrow pore one law gives 52~nm and the other 24~nm. The thinner film increases resistance along the wall. The thicker film increases the opening loss. At the crossing these changes, including the finite-length corrections, cancel. The wide pores already have identical films under both laws. The two laws thus give the same high-pressure coefficient in each pore. This cancellation requires the opening loss to depend on the core radius.

The two true ratios are 1 and 2.17, yet eqn~(21) returns 3.12 for both. The length difference in the denominator nearly equals the leading wall term. The narrow-pore coefficient, however, exceeds the reference value by about twice that term under both laws, whereas the leading order predicts 1.17 times for equal fractions and zero for equal thicknesses. The loss of information arises from the cancellation in the narrow pore. It persists to high accuracy at finite pressures. The full narrow-pore times differ by less than 0.038\% at 400, 900 and 3600~Pa.

\suppsub{Testing a fixed film at different pressures}

For Table~3 we solved the implicit equation in Section~\ref{sup:speed} separately at each setting. The controls had a film fraction of 0.01 everywhere. We fitted one constant thickness per radius. None of the three fits to noiseless means reached a film bound. Widening the bounds left the results unchanged at the precision in the table.

We used the same timing, sizing and calibration errors across designs and generating laws. Each reassigned passage retained its timing error. We fitted six parameters to five or six mean log times and two independent readings. Each comparison uses the empirical 95th percentile of its own 256 fixed-film control scores. The cutoffs were 3.504, 3.499 and 6.335 in the order of Table~3. The counts describe these simulations and have no general significance level.

We screened 8192 candidate points and refined ten starts per trial. All starts converged. Only the fits to speed-dependent films with a single long-pore time at 400~Pa reached a bound, in 13 trials. We checked the scores against the simulated mean log times, the independent readings and the full transit integral.

\suppsub{Viscosity profiles and the role of a third length}

We asked how far viscosity could vary while retaining a good fit to the noiseless means. We used the first and third allocations in Table~3. They provide five and six mean times, respectively, with an independent size reading and pressure calibration in each case. With one film thickness per radius, the fits have six unknowns including viscosity. A free inlet coefficient adds a seventh.

We imposed viscosities from 0.10 to 0.60~Pa\,s in steps of 0.01~Pa\,s and minimised eqn~(12) over the other parameters. We used the standard film bounds and either fixed the inlet coefficient at unity or allowed it to vary from 0.01 to 100 without a penalty. The fitted coefficients ranged from 0.333 to 2.004. With a free coefficient, the score stayed below 0.000063 throughout both profiles.

We started the search from the reference properties, candidates drawn from 512 Sobol points and neighbouring solutions in both directions. Of 1624 starts, 24 failed to converge, all with the coefficient fixed. All 204 selected fits converged and none reached a bound. Independent integration in the volume coordinate with 256 nodes changed the scores by less than $2\times10^{-10}$.

For the third allocation with a free inlet coefficient, the weighted sensitivity matrix has eight rows and seven columns. Its largest and smallest singular values at the reference properties are 443 and 0.00547. We obtained the derivatives by complex steps and checked them by centred differences. The matrix has full column rank, yet the profile is nearly flat over the viscosity range tested.

To compare calibrations, we added an independent reading of the log inlet coefficient or two readings of log film thickness, one for each radius. Each reading had a standard error of 0.05 and added a row with 20 in the corresponding column and zeros elsewhere. For a known coefficient we removed its column. We evaluated local standard deviations by singular value decomposition and checked them by QR factorisation. With only the two film readings added, the local standard deviation of log viscosity was 1.02. This large value indicates weak sensitivity. The calculation assumes the same inlet coefficient in all three pores.

Could three lengths at a single radius separate viscosity, film thickness and the inlet coefficient? We evaluated the exact high-pressure coefficients at lengths of 8, 12 and 16~\textmu m, holding the pore radius, drop size and carrier viscosity fixed. At the reference properties the logarithmic Jacobian with respect to these three unknowns has singular values
\[
 1.807,\qquad 0.1164,\qquad 1.88\times10^{-8}.
\]
The map is locally invertible, with a condition number of $9.6\times10^7$. Doubling the viscosity and matching the outer two lengths by adjusting the other parameters left a relative difference of only $1.3\times10^{-8}$ at the middle length. The finite-pressure fits above use two lengths and two radii.

\suppsub{Prediction at a different drop size}

We tested predictions for drop radii from 8 to 14~\siMicron{} in steps of 1~\siMicron{} at 150, 900 and 3600~Pa in the reference pore. All drops span both openings and pass. Figure~7b gives the largest absolute error over these three pressures at each radius.

For the circles we used the inlet-only model throughout and generated times with equal film fractions. We fixed tension, radius and pressure gain at their input values for the third allocation in Table~3. We fixed the viscosity at 0.400~Pa\,s, twice its input value. The fitted inlet coefficient was 0.50006 and the films were 55.41 and 25.54~nm thick. All 25 starts converged. The largest absolute prediction error for the smaller drops was 0.103\%.

The diamonds in Fig.~7b show a separate sensitivity test. We scaled the inlet coefficient for each smaller drop by the ratio of its prescribed-shape Stokes coefficient per end to that of the 15~\textmu m drop (Section~\ref{sup:stokes}). At a viscosity ratio of 200 and a 1\% film, this ratio rose from 0.686 at 8~\textmu m to 0.972 at 14~\textmu m. The calculation uses this size dependence as an imposed perturbation. With all other properties held fixed, transferring the larger drop's coefficient overpredicted the three times by 33.1 to 34.5\% at 8~\textmu m and by 2.2 to 2.3\% at 14~\textmu m.

\suppsection{Resolved Stokes flow at the openings}{sup:stokes}

\suppsub{Problem and method}

We solved the axisymmetric Stokes equations for the prescribed shapes of Fig.~2. The prescribed normal motion constrains both caps. Reflection then exchanges the inlet and outlet, allowing us to test the equal-opening approximation for this path. The traction required to impose that motion need not satisfy the stress balance at a free interface. Section~\ref{sup:free} examines drops whose shapes evolve with the flow.

The drop fills the caps and the core. The carrier liquid fills the film and two hemispherical reservoirs with no-slip end walls and Sampson flow at their outer boundaries.\textsuperscript{31} Velocity and tangential stress are continuous across the interface. A penalty enforces its normal velocity. We used Taylor--Hood elements on quadratic triangles conforming to the interface, with refinement near the rims, along the interface and in the film. Each mesh served viscosity ratios from 10 to $10^5$.

For each configuration we computed two flows. In A the drop advances with the prescribed kinematics and the total flow obeys $Q=cJ$. In B the shape is fixed and carrier liquid leaks past it. We scaled the flux in B to the drop throughput in A. Let $\varepsilon_A$ and $\varepsilon_B$ denote their dissipations per squared throughput and $\varepsilon_{AB}$ the corresponding bilinear cross term. Adding a multiple of B to A and minimising half the dissipation less the pressure power over that multiple gives
\[
 \mathcal R^*=\varepsilon_A-\frac{\varepsilon_{AB}^2}{\varepsilon_B},\qquad
 c^*=c-\frac{\varepsilon_{AB}}{\varepsilon_B}.
\]
The total flow is then $Q=c^*J+\Delta P/\varepsilon_B$. The resolved high-pressure coefficient is
\[
 M_{\rm res}=A_c\int_0^{D+L}\frac{\mathcal R^*}{c^*}\,d\xi .
\]
At finite pressure we used $\mathcal R^*$ and $c^*$ in eqn~(11) with the capillary load of the prescribed path. We sampled five configurations in each of stages I and II and nine in stage III up to the midpoint, then reflected them for the rest of the path.

For the equal-opening comparison, one drop term acts during entry and exit and two during full occupancy. With $M_{\rm eq}(0)$ and $M_{\rm eq}(1)$ the values for zero and unit coefficient per drop opening, the common coefficient that matches $M_{\rm res}$ is
\[
 \chi_{\rm eq}=\frac{M_{\rm res}-M_{\rm eq}(0)}{M_{\rm eq}(1)-M_{\rm eq}(0)}.
\]
This coefficient refers to the prescribed shapes. With a 1\% film, constraining the resolved flow to $Q=cJ$ changed it by less than 4.6\% in the reference and long pores and by less than 12.4\% in the narrow pore. With a 10\% film at a viscosity ratio of ten, the change was 26\% in the reference pore and 59 to 128\% in the geometry of Table~\ref{tab:lengths}.

The relative error for coaxial flow in a core and film was below $5\times10^{-12}$. For a spherical drop translating through unbounded carrier the dissipation agreed with the Hadamard--Rybczynski solution within $6.1\times10^{-4}$ on the reference mesh and $7.2\times10^{-6}$ on a mesh with elements four times smaller, over viscosity ratios from 0.1 to $10^4$. At a ratio of $10^5$ the drop dissipation agreed within 0.21\% with a separate calculation for an inviscid carrier.

Multiplying element sizes by 0.71 changed $M_{\rm res}$ for the reference passage by less than 0.6\% at every viscosity ratio. Local resistance was more sensitive. Near the start of stage III, halving element sizes in two steps lowered the resistance by 2.4\% at a viscosity ratio of 200 and 3.0\% at $10^5$. Both steps gave similar changes, so local convergence remains uncertain. At the midpoint of stage III, increasing the reservoir size or changing the penalty changed the resistance by less than 0.14\% at a viscosity ratio of 200.

\suppsub{Coefficients and their geometry dependence}

\begin{figure}[!htb]
\centering
\includegraphics[width=.93\linewidth]{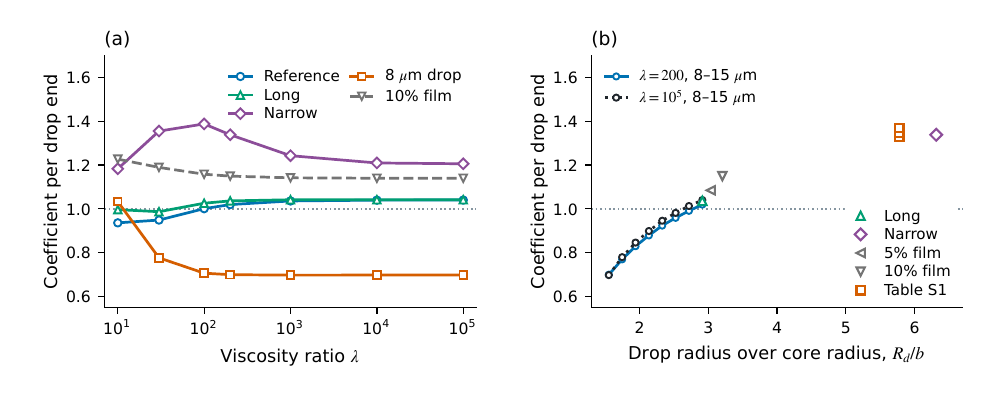}
\captionof{figure}{Opening losses for prescribed drop shapes in two-phase Stokes flow under the equal-opening convention. (a) Coefficient per end that matches the integrated high-pressure resistance at each viscosity ratio. The film occupies 1\% of the pore radius unless indicated. The 8~{\fontfamily{ptm}\selectfont\textmu}m drop passes through the reference pore. (b) Whole-passage coefficient against the ratio of drop radius to core radius at a viscosity ratio of 200. Lines join drops of radius 8 to 15~{\fontfamily{ptm}\selectfont\textmu}m in the reference pore, also shown at a viscosity ratio of $10^5$. Squares denote the geometries in Table~S1. Dotted horizontal lines mark unity.}\label{sup:stokesFig}
\end{figure}

In flow A each cap at the midpoint of the reference passage dissipates 0.88 to 0.89 times the unit drop opening term at viscosity ratios of 10, 200 and $10^5$. The equality follows from the imposed symmetry. Figure~\ref{sup:stokesFig}a compares coefficients integrated over the whole passage.

At a viscosity ratio of 200 the coefficient $\chi_{\rm eq}$ for the full passage rises from 0.70 to 1.02 as the drop radius increases from 8 to 15~\textmu m in the reference pore (Fig.~\ref{sup:stokesFig}b). For the larger drop it is 1.04 in the long pore, 1.34 in the narrow pore and 1.15 with a 10\% film in the reference pore. In the three pores of Table~\ref{tab:lengths}, $\chi_{\rm eq}$ ranges from 1.56 to 2.25 at the viscosity ratio of 10 used there. The slope of the resolved time against length is 1.6 times that of the equal-opening model.

At a viscosity ratio of 200, doubling the reference length raises $M_{\rm res}$ by 13.9\%, compared with 12.6\% for equal openings. Refining the mesh or sampling stage III more densely gives 14.0\% in either case. At $10^5$ the corresponding resolved increases are 0.18\%, 0.23\% and 0.28\%. Using alternate subsets of the stage III samples gives 0.07\% and 0.31\%. Mesh refinement changes each passage coefficient by more than this small length effect.

\suppsub{Fitting times from the resolved flow}

We interpolated $\mathcal R^*$ and $c^*$ by monotone cubics within each stage to compute six mean times at a viscosity ratio of 200. We used the third allocation of Table~3 at 3600~Pa with a 1\% film in every pore. From 27 starts we fitted tension, viscosity, radius, pressure gain and one film fraction per radius with the score of eqn~(12). The initial film fractions ranged from 0.2 to 3\% and the bounds were 0.01 and 20\%.

With equal openings and unit coefficients the fitted viscosity was 0.50\% high. The fitted films were 45.7 and 9.7~nm for inputs of 52 and 24~nm. Linear interpolation or half the stage III samples gave viscosity errors of 0.36 and 0.70\%. Imposing $Q=cJ$ increased the viscosity error to 4.4\% and the thickness ratio to 6.11. Fitting the inlet model to these same prescribed-shape times gave 0.400~Pa\,s for an input of 0.200~Pa\,s, with a maximum time error of 1.51\%. This comparison measures the effect of fitting a different opening rule to a symmetric path.

Supplying $\chi_{\rm eq}$ for each pore in the equal-opening model gave a thickness ratio of 2.16 for an input of 2.17. Starting instead at film fractions of 6, 10 and 15\% in the narrow pore yielded a second solution with a 249~nm film there and a thickness ratio of 0.21. The times then agreed within 0.58\% with a score of 0.084. Selecting the thin-film solution would require an independent bound on the film thickness.

We also repeated the 256 paired trials of Fig.~\ref{sup:pairedFig}a with a common film fraction. As a sensitivity test we assigned the numerical values of $\chi_{\rm eq}$ to the inlet in both generation and fitting, keeping them fixed as the fitted properties varied. At an upper pressure of 3600~Pa, the root mean squared error in log viscosity changed from 0.048 to 0.058 with a narrower second pore and from 0.054 to 0.055 with a longer one. Here the change in coefficients reverses the ordering of the two designs. These prescribed-shape values do not calibrate the inlet of a freely deforming drop.

\suppsub{Limits of the prescribed shapes}

Pinning the caps at the edge of the core leaves a gap between each cap and the end face. Carrier liquid entering or leaving the film must pass through this gap. Rounding the rim with a radius of 0.05 to 0.4 core radii lowered the loss of a large drop entering a pore by 14 to 39\% for an inviscid carrier. Applying these coefficients to a cell would require its shape near each rim.

\suppsection{Timing a drop with a freely deforming interface}{sup:free}
\suppsub{Passage and exit criteria}

To test what two passage times reveal about viscosity, we simulated the moving interface without prescribing a film thickness. We fitted viscosity and a common thickness to the two times. The simulated films then let us check that assumption and calibrate the opening coefficient separately in each pore.

\siSub{Flow and film model}
We used Basilisk (https://basilisk.fr), whose numerical scheme is close to that of the Gerris solver,\textsuperscript{35} to simulate axisymmetric flow of two incompressible Newtonian liquids with a volume-of-fluid method. The momentum equation retains local acceleration and omits convective acceleration. The two liquids have the same numerical density. This density affects both the transient flow and the capillary limit on the time step.

The liquids started at rest with the front of a spherical drop 1~\siMicron{} upstream of a sharp-edged pore. The pore radius was 5.2~\siMicron{} and the length was 8 or 16~\siMicron{}. The carrier viscosity was 1~mPa\,s and the interfacial tension was 0.5~mN/m. We imposed a constant pressure difference between the ends of the 204.8~\siMicron{} domain, with the pore inlet 32~\siMicron{} from the upstream end. We imposed no slip on the partition and pore wall and free slip at the outer reservoir radius of 51.2~\siMicron{}.

We refined an adaptive quadtree grid near the interface and the pore wall. To vary the film thickness we added a repulsive normal stress to the capillary stress. For an interface segment with its centroid a distance $d$ from the nearest solid surface, the added stress was
\[
 \Pi(d)=\begin{cases}
 \Pi_0\exp(-d/\ell_{\rm w}), & d<10\ell_{\rm w},\\
 0,&d\geq 10\ell_{\rm w}.
 \end{cases}
\]
The decay length was 0.30~\siMicron{} except where indicated.

\siSub{Timing and film thickness}
At each step we selected cells within half a pore radius of the axis where the drop occupied more than half the volume. The furthest downstream and upstream cell centres defined the front and rear markers. We timed the interval from the front crossing the inlet to the rear crossing the outlet.

During full occupancy the front lay beyond the outlet and the rear upstream of the inlet. Every 50 steps we averaged the radial gaps from the wall to interface segments within 1~\siMicron{} of the pore midpoint. We used segments in the outer half of the pore radius whose normals had a larger radial than axial component in magnitude. We averaged these readings over time to obtain $\bar h$.

For the viscosity fits we required a single interval of full occupancy, a midpoint film of at least two finest cell widths at every sample, a mean thickness below 20\% of the pore radius and a peak volume error below 1\%. The midpoint criterion leaves the gap at the pore rims unconstrained.

\suppsub{What can two pore lengths distinguish?}

The drop radius was 10~\siMicron{} and the viscosity ratio was 25. We divided the imposed pressure difference by the nominal threshold $P_{c,0}=2\sigma(1/r-1/R_d)$, here 92.3~Pa. At 10 and 39 times this threshold the repulsion amplitudes were 3 and 12.5~kPa, respectively.

\siSub{Fitting two times}
For each pair in Table~\ref{tab:siFilm} we set $\chi=1$ and solved eqn~(11) for viscosity and a common film thickness at known tension, size and pressure. We minimised the sum of squared relative time errors in log viscosity and log thickness, starting at 0.020~Pa\,s and 0.42~\siMicron{}. We bounded viscosity between $10^{-5}$ and 3~Pa\,s and the film fraction between 0.002 and 0.30. We accepted local solutions with both relative errors below $10^{-8}$ in magnitude.

For comparison, setting the coefficient to unity at both drop openings during full occupancy returned 49.2 to 52.9\% of the input viscosity. For the phase-field times in Table~\ref{tab:lengths} we raised the minimum film fraction to 0.003. The inlet model returned 74 to 94\% of the input across the three pairs of lengths. Varying each graph reading independently by $-3$, 0 or $+3$\% widened the range to 58 to 113\%.

\siSub{Calibrating each pore}
At the input viscosity and the simulated mean thickness for each pore, the model time $T_{\rm mod}$ varies linearly with $\chi$. Matching the detector time $T$ gives
\[
 \chi=\frac{T-T_{\rm mod}(0)}{T_{\rm mod}(1)-T_{\rm mod}(0)}.
\]
\par\medskip\noindent\begin{minipage}{\linewidth}
\captionof{table}{Passage times, mean midpoint films and inlet coefficients fitted to individual passages on the 0.05~\siMicron{} grid. Subscripts give pore lengths in \siMicron{}. Both liquids have density $\rho$. The time step is bounded by $\Delta t_{\max}$.}\label{tab:siFilm}
\siTab
\begin{tabular*}{\linewidth}{@{\extracolsep{\fill}}rrrrrrrrr@{}}
\toprule
$\Delta P/P_{c,0}$ & $\rho$ & $\Delta t_{\max}$ & $T_8$ & $T_{16}$ & $\bar h_8$ & $\bar h_{16}$ & $\chi_8$ & $\chi_{16}$ \\
 & (kg/m$^3$) & (ns) & (ms) & (ms) & (\siMicron) & (\siMicron) &  &  \\
\midrule
10 & 8000 & 25.231 & 1.82624 & 2.30475 & 0.353 & 0.429 & 0.952 & 0.950 \\
10 & 8000 & 8.921 & 1.86419 & 2.37502 & 0.326 & 0.401 & 0.974 & 0.987 \\
10 & 1000 & 8.921 & 1.75873 & 2.22969 & 0.394 & 0.467 & 0.908 & 0.911 \\
39 & 2000 & 12.616 & 0.45641 & 0.56887 & 0.456 & 0.536 & 0.942 & 0.945 \\
39 & 2000 & 8.921 & 0.45830 & 0.57088 & 0.446 & 0.527 & 0.948 & 0.950 \\
39 & 1000 & 8.921 & 0.45257 & 0.56324 & 0.468 & 0.550 & 0.931 & 0.931 \\
\bottomrule
\end{tabular*}
\end{minipage}\par\smallskip
\siSub{Separating the effects of time step and density}
At fixed density we reduced the maximum step from the capillary limit to 8.921~ns. We then reduced the density to 1000~kg/m$^3$ at that same step limit. The recorded steps matched to a relative tolerance of $10^{-9}$ from the start until the first of the two exit signals in each density comparison.

At ten times the threshold and 8000~kg/m$^3$, the shorter step increased the transit time by 2.1\% in the short pore and 3.0\% in the long pore. It raised the viscosity estimate by 2.67 percentage points of the input. With the same step limit, lowering the density shortened the two times by 5.7\% and 6.1\%, respectively. The mean film thickened by 20.8\% in the short pore and 16.4\% in the long pore. The density change lowered the viscosity estimate by 7.41 percentage points of the input.

At 39 times the threshold and 2000~kg/m$^3$, the shorter step increased both times by less than 0.5\%. It raised the viscosity estimate by 0.52 percentage points of the input. Halving the density at matched steps shortened the times by 1.25\% in the short pore and 1.34\% in the long pore. This lowered the viscosity estimate by 1.73 percentage points of the input.

\siSub{Predicting the long-pore time}
We next fixed the input viscosity and calibrated $\chi$ on the short pore alone. To predict the increase in time on doubling the length, test A used the long pore's simulated film and test B used the short pore's film for both lengths. We report the excess over the simulated increase as a percentage of that increase. At ten times the threshold and 1000~kg/m$^3$, with a step limit of 8.921~ns, the errors were $-0.7$\% and $+8.6$\%, respectively. At 39 times the threshold and 1000~kg/m$^3$, they were $-0.2$\% and $+4.7$\%. The increase in time is sensitive to how the film changes with length.

\siSub{Grid refinement}
We kept the wall refinement band at 0.50~\siMicron{} plus one local cell width. The capillary step limit decreased with cell width. Table~\ref{tab:siPressure} therefore tests how the time and inferred coefficient respond to simultaneous refinement in space and time. Across pressures, both wall repulsion and density vary. The decay length at 100 times the threshold was 0.60~\siMicron{}. From 1.625 to 5 times the threshold, the inlet model with a unit coefficient and the simulated mean film gave 1.10 to 1.17 times the simulated transit time on the 0.05~\siMicron{} grid.
\par\medskip\noindent\begin{minipage}{\linewidth}
\captionof{table}{Grid refinement at fixed density and wall repulsion for each pressure and length. Times are in ms under the indicated cell widths in \siMicron{}. The last three columns give percentage changes in time, mean film thickness and fitted coefficient from 0.10 to 0.05~\siMicron{}, relative to the coarser grid. At 39 times the threshold the series starts at 0.10~\siMicron{}.}\label{tab:siPressure}
\siTab
\begin{tabular*}{\linewidth}{@{\extracolsep{\fill}}rrrrrrrrrr@{}}
\toprule
$\Delta P/P_{c,0}$ & $L$ & $\Pi_0$ & $\rho$ & \multicolumn{3}{c}{Time (ms)} & \multicolumn{3}{c}{Change (\%)} \\
\cmidrule(lr){5-7}\cmidrule(lr){8-10}
 & (\siMicron) & (kPa) & (kg/m$^3$) & 0.20 & 0.10 & 0.05 & $T$ & $\bar h$ & $\chi$ \\
\midrule
1.625 & 8 & 2 & 72000 & 16.74 & 16.432 & 16.481 & $+0.30$ & $+0.60$ & $+0.13$ \\
2 & 8 & 2 & 48000 & 11.945 & 10.876 & 10.832 & $-0.41$ & $+0.84$ & $-0.76$ \\
3 & 8 & 2.5 & 24000 & 6.6353 & 6.2998 & 6.2718 & $-0.44$ & $+0.42$ & $-0.67$ \\
5 & 8 & 3 & 16000 & 3.6456 & 3.5322 & 3.5113 & $-0.59$ & $-0.75$ & $-0.63$ \\
10 & 8 & 3 & 8000 & 1.7458 & 1.8337 & 1.8262 & $-0.41$ & $-11.81$ & $-1.16$ \\
10 & 16 & 3 & 8000 & 2.3051 & 2.3534 & 2.3048 & $-2.07$ & $-5.91$ & $-4.37$ \\
20 & 8 & 6 & 4000 & 0.85038 & 0.88208 & 0.89408 & $+1.36$ & $-12.20$ & $+1.85$ \\
39 & 8 & 12.5 & 2000 & \siMissing & 0.44988 & 0.45641 & $+1.45$ & $-14.29$ & $+2.79$ \\
39 & 16 & 12.5 & 2000 & \siMissing & 0.56724 & 0.56887 & $+0.29$ & $-9.45$ & $+0.15$ \\
100 & 8 & 12.5 & 800 & 0.16465 & 0.16661 & 0.1724 & $+3.47$ & $-22.39$ & $+5.46$ \\
\bottomrule
\end{tabular*}
\end{minipage}\par\smallskip
Refining from 0.10 to 0.05~\siMicron{} changed every time by less than 3.5\%. The time difference between lengths fell by 7.9\% at ten times the threshold and by 4.2\% at 39 times. The inferred viscosity changed from 96.3 to 95.9\% and from 92.6 to 94.0\% of the input, respectively.

At 39 times the threshold and 2000~kg/m$^3$, halving the cell width from 0.05 to 0.025~\siMicron{} changed short- and long-pore times by $+0.09$\% and $-0.49$\%, respectively. The corresponding changes were $-5.24$\% and $-2.72$\% for mean film thickness and $+0.19$\% and $-0.99$\% for the fitted inlet coefficient. The time difference changed by $-2.85$\%. The fitted viscosity fell from 94.0 to 93.8\% of the input.

Matching the extrapolated time $2T_8-T_{16}$ at the input viscosity with each pore's simulated film gave a common $\chi$. The two refinements from 0.10 to 0.025~\siMicron{} increased this intercept by 3.44\% and 1.05\%. Relative to the finer grid, the absolute changes in $\chi$ were 5.44\% and 1.47\% for the inlet model and 5.30\% and 1.43\% for equal openings. Only the last refinement met the 5\% tolerance for both models with either grid as reference.

At 100 times the threshold, refining from 0.05 to 0.025~\siMicron{} gave $+2.36$\% in time and $-12.21$\% in film thickness. The minimum sampled distance to a solid during full occupancy fell from 45 to 29~nm (0.90 and 1.17 cell widths). A stable transit time alone does not establish that the grid resolves the film.

\siSub{Wall repulsion}
At 2 to 5 times the threshold, films with repulsion amplitudes of 1 to 1.75~kPa failed screening. At 10, 20 and 39 times the threshold, an amplitude of 12.5~kPa and decay length of 0.60~\siMicron{} gave short-pore films of 26 to 46\% of the radius. All three passed the grid and volume tests but exceeded the thickness limit. Setting $\chi=1$ overestimated their times by 34 to 42\%.

\suppsub{Does the rear marker follow the drop to the outlet?}

We checked the exit criterion separately at 3.6~kPa, a viscosity ratio of 200 and a numerical density of 10\,000~kg/m$^3$. Without wall repulsion the detector signalled an exit in seven of eight simulations with drop radii of 10 and 15~\siMicron{}, both lengths and cell widths of 0.10 and 0.05~\siMicron{}. In those seven passages the minimum distance to a solid was at most half a cell at every sample during full occupancy.

For the smaller drop on the finer grid the rear marker advanced 7.35~\siMicron{} in one sampling interval in the short pore and 5.00~\siMicron{} in the long pore. In each case the apparent speed exceeded the maximum axial speed sampled at both ends of the interval. For the larger drop in the long pore on the finer grid we stopped after more than 19~ms without a midpoint film reading. The peak volume error was 0.34\%. A near-axis exit signal and volume conservation alone cannot establish that the entire drop has cleared the pore.

\end{document}